# VulDQAudit: An Evidence-Based Quality Assessment of Vulnerability Datasets

Jaydeep Chakraborty[1] and Amit Kumar Das[2]

[1] Research Scholar, Dept. of Computer Science, UEM Kolkata, India

[2] Professor, Dept. of Computer Science, IEM Kolkata, India

**Abstract**

The closest prior audit of vulnerability datasets examined four function-level datasets and found 20–71% of labels inaccurate in the three real-world ones and 17–99% of samples duplicated; other studies use different criteria, so their results cannot be compared across resources. We propose VulDQAudit, which rates each resource on seven quality dimensions with a five-point ordinal rubric tied to documented evidence, and apply it to the 24 dataset-bearing resources among 32 datasets and benchmarks released between 2012 and 2026. The seven ratings form a quality profile and are combined into a Weighted Dataset Quality Index (W-DQI). A Label Evidence Profile records each label’s class, evidence source and one of six verification levels, so that the evidence behind positive and negative labels can be compared. W-DQI ranges from 1.60 (Draper VDISC) to 4.40 (ARVO), and the four highest-scoring resources all provide repository-level context, executable validation or both; equal weighting leaves the ranking almost unchanged (Spearman’s $\rho = 0.99$). Resources released since 2023 average a W-DQI of 3.14 against 2.06 for earlier ones, and their mean Provenance Quality rises from 3.7 to 4.5. Reproducibility/Executability (mean 1.8 on the 1–5 scale) and Dataset Independence (1.9) are the weakest dimensions: 15 of 24 resources score 1 on the first and 12 on the second. Future datasets therefore most need executable validation and leakage-aware splits, together with recorded evidence for negative labels.

## 1 Introduction

Software vulnerabilities are weaknesses in software design, implementation or configuration that can be exploited to compromise the confidentiality, integrity or availability of a system [1]. The U.S. Department of Homeland Security, citing the Software Engineering Institute, estimates that nearly 90% of security incidents arise from design or implementation defects [2]. Detection methods now range from rule-based static analyzers to machine-learning classifiers, deep neural networks, large language models (LLMs) and autonomous agents, and each is trained or evaluated on vulnerability datasets [3]. These datasets differ widely in what they contain: Juliet [4] provides small synthetic test programs, Big-Vul [5] provides C/C++ functions extracted from vulnerability-fixing commits, and ARVO [6] provides complete repositories in which each vulnerability can be rebuilt and triggered.

Across these datasets, label errors, missing context and leakage between training and test data still limit how reliably detection methods can be evaluated: independent audits report that 20–71% of labels in widely used datasets are inaccurate and 17–99% of samples are duplicated [7]. Many datasets also lack code context, under-represent complex vulnerability types, cannot be executed, and treat the absence of a known vulnerability as evidence that code is secure (Section 2.2). Prior work has measured some of these problems for a few function-level datasets [7] or catalogued datasets without a common quality model [3, 8], but no study has assessed function-level, repository-level and executable resources against the same evidence-based criteria.

This paper presents VulDQAudit, an evidence-based framework for assessing the documented quality characteristics of vulnerability datasets across seven dimensions. Its contributions are:

1. **Structured Corpus Review:** A structured review of 32 vulnerability datasets and benchmarks released between 2012 and 2026 (Section 3.1), identifying corpus-level trends in representation, evidence, provenance and executability (Section 3.3).
2. **Seven-Dimensional Quality Framework:** Seven dimensions: Label Validity (LV), Evidence Strength (ES), Context Completeness (CC), Provenance Quality (PQ), Dataset Independence (DI), Vulnerability Diversity (VD) and Reproducibility/Executability (RE) with an operational rating rubric (Sections 4.2 and 4.3).
3. **Weighted Dataset Quality Index (W-DQI):** An evidence-based assessment procedure, applied to the 24 resources that contain an underlying dataset, with every score justified in Table S1 (Sections 4.3 and 6.1).
4. **Label Evidence Profile:** A record of each label’s class, evidence source and verification level, with graded evidence levels that make the asymmetry between positive- and negative-label evidence explicit (Section 4.1).

W-DQI scores range from 1.60 to 4.40. Repository-level and executable resources rank highest, while Reproducibility/Executability (mean 1.8) and Dataset Independence (mean 1.9) are the weakest dimensions. The ranking is almost unchanged when all dimensions are weighted equally.

Section 2 introduces the terminology and discusses the limitations of existing vulnerability datasets. The review of datasets, benchmarks and previous quality assessment studies in Section 3 establishes the research gap. Section 4 introduces the VulDQAudit framework, its assessment algorithm and a worked example. The materials and assessment methodology are described in Section 5. Section 6 discusses the assessment results and their implications, followed by the conclusion in Section 7.

# 2 Background

## 2.1 Terminology

We adopt the following definitions:

- **Resource:** A dataset or benchmark; the unit of analysis in this study. We classify each resource as dataset-only, benchmark-only or a combined dataset-and-benchmark resource (Table 1).
- **Dataset:** A collection of software artifacts labeled as vulnerable (positive) or non-vulnerable (negative), used for training or evaluating vulnerability detection methods. Some datasets also record the CVE identifier, CWE type and fixing commit of each sample (e.g., CVEfixes [9]).
- **Benchmark:** A resource that fixes how models are compared: it specifies the task, the evaluation metric and the test procedure, and may also supply fixed data splits or an execution environment (e.g., SecRepoBench [10]).
- **Task:** A specific problem that a model is expected to solve, such as binary vulnerability classification, line-level localization or patch generation.
- **Model:** Any vulnerability detection method evaluated on a resource, from a trained classifier to an LLM or an autonomous security agent.
- **Environment:** An execution setup in which a vulnerability can be reproduced and a proposed fix tested.
- **Proof-of-concept (PoC):** An input, script or exploit that triggers a reported vulnerability when the software runs (also referred to as proof-of-vulnerability, PoV).

## 2.2 Limitations of Existing Vulnerability Datasets

Despite significant progress, vulnerability detection datasets still have several limitations that weaken model evaluation and reduce confidence in reported results. Many of these problems have been documented before. Croft et al. reviewed 61 software vulnerability prediction studies published between 2007 and 2020 and organized the data-preparation challenges reported in those studies into a taxonomy of 16 issues [11]. Their later empirical study of four widely used datasets found 20–71% of vulnerability labels to be inaccurate and 17–99% of samples to be duplicated [7]. Recent surveys report similar problems across a wider range of resources [3, 8]. This subsection examines six of them: missing context in function-level samples (Section 2.2.1), class imbalance and bias toward common vulnerability types (Section 2.2.2), label noise introduced by commit-based heuristics (Section 2.2.3), weak evidence for negative labels (Section 2.2.4), duplication and leakage between training and test data (Section 2.2.5), and the absence of executable verification environments (Section 2.2.6).

### 2.2.1 Lack of Context at the Function Level

Many vulnerability detection datasets use function-level representations that cannot capture cross-file dependencies, external initialization, configuration and shared state necessary for the discovery of real-world vulnerabilities [3]. This loss of context can make it harder to distinguish vulnerable code from benign code, increasing false positives and false negatives [3]. Empirical studies support this concern. Risse and Böhme found that state-of-the-art models were unable to distinguish vulnerable functions from their patched counterparts, indicating that predictions depend on features unrelated to the vulnerability [12]. A follow-up study of functions from popular datasets concluded that, in almost all cases, whether a function is vulnerable cannot be decided without further context, and that high scores on these datasets can be reached using word counts alone [13]. Similarly, the MONO authors report that 89% of the vulnerabilities they analyzed require multi-function context [14].

### 2.2.2 Type Bias and Class Imbalance

In real-world software, vulnerable instances tend to be far fewer than non-vulnerable instances. Consequently, many existing datasets are heavily skewed toward the majority non-vulnerable class, which leads to deceptively high classification accuracy but poor recall of vulnerabilities. Chakraborty et al. showed that models which perform well on curated or synthetic datasets perform poorly when evaluated on realistic, imbalanced data, and they rebalanced their training data to counter this effect [15]. In widely used commit-derived datasets such as Big-Vul, CrossVul, CVEfixes, DiverseVul and MegaVul, vulnerable functions account for only 4–6% of all functions; ICVul raises this share to 41% by retaining only functions changed in fixing commits [16], a more balanced distribution that is, however, less representative of real codebases. Moreover, many datasets are dominated by a few common CWE categories. Complex vulnerability categories such as cryptographic vulnerabilities, privilege-escalation vulnerabilities, and concurrency-related bugs are heavily underrepresented. This imbalance limits the generalization ability of the trained models over different vulnerability types [3, 8].

### 2.2.3 Label Noise from Commit-Based Heuristics

Most commit-derived datasets label every function changed in a security-fixing commit as vulnerable, including changes unrelated to the root cause, while functions on the vulnerable execution path that the fix did not touch are not labeled vulnerable [3]. This problem was first studied for general defect data: Herzig and Zeller found that up to 15% of bug-fixing commits in five Java projects contained tangled, unrelated changes, causing at least 16.5% of source files to be wrongly associated with bug reports [17]. Vulnerability datasets built from security-fixing commits inherit the same problem [18].

For vulnerability data, independent audits report label accuracy of 25% for Big-Vul, 47.8% for CrossVul, and 51.7% for CVEfixes [19], and 20–71% inaccurate labels across Big-Vul, Devign, and D2A [7]. A separate manual review found that only 39–65% of functions labeled vulnerable in Devign, Big-Vul, and DiverseVul actually contained a vulnerability [13]. The CleanVul authors estimate that commit-derived datasets typically contain 40–75% noise because every change in a vulnerability-fixing commit is labeled as vulnerability-related [18]. Noise also arises at the level of whole commits: ICVul’s Eliminate Suspicious Commit (ESC) technique flags fixing commits that are themselves vulnerability-contributing, span several CWE types, have unclear messages (such as merges), or change an unusually large number of functions. In doing so, it removes 9.6% of reachable fixing commits, accounting for 23.8% of total functions (4,813 functions) and 24.2% of vulnerable functions (2,003 functions) [16]. Such filtering still labels every function changed by a retained commit as vulnerable, so Croft et al. treat a noise-free dataset as infeasible and instead train detectors with noisy-label learning [20].

### 2.2.4 Weak Evidence for Negative Labels

Negative labels are often assigned by exclusion rather than by checking the code: ReVeal, for example, labels every function not changed by a Chromium or Debian security patch as clean [15]. Croft et al. observed that historically reported vulnerabilities provide a label source only for the vulnerable class, so the remaining code is treated as non-vulnerable by default [11]. Jimenez et al. examined this assumption across 1,898 real-world vulnerabilities from 74 releases of three security-critical systems (including vulnerabilities not yet discovered at release time), finding that removing future labeling knowledge caused mean MCC to fall from 0.43–0.77 to 0.08–0.22, while precision dropped from 44.7–83.3% to 19.4–44.6% and recall changed from 33.5–76.5% to 1.6–26.2% [21]. Neither study distinguishes the levels of evidence behind a negative label.

A negative label may rest on a manual review that found no vulnerability, a static-analysis run with no finding, code left unchanged by a security patch (as in ReVeal [15]), the absence of an associated CVE, or selection by the construction procedure, as with Juliet’s flaw-free test cases [4]; these correspond to different verification levels in Table 4. Many datasets implicitly treat positive and negative labels as symmetric binary outcomes, whereas “no known vulnerability” is not equivalent to “demonstrably vulnerability-free.” When a model correctly detects an undiscovered vulnerability in a negatively labeled sample, the evaluation records the prediction as a false positive. Models may also learn patterns introduced by negative-sample selection rather than the actual characteristics of vulnerabilities, leading to inflated evaluation scores.

### 2.2.5 Duplication and Data Leakage

Allamanis showed that duplicated code can raise the reported performance of machine learning models of code by up to 100% compared with de-duplicated datasets [22]. Vulnerability datasets are particularly affected: Croft et al. found 17–99% of samples to be duplicates [7]. Leakage between training and test data takes six forms [3]:

- **Exact duplicates:** identical or normalization-equivalent samples appear in both partitions.
- **Near-duplicates and clones:** structurally or semantically similar code appears in both partitions.
- **Split vulnerable/fixed pairs:** a vulnerable function and its fixed version fall into different partitions.
- **Repository overlap:** samples from the same project, sharing coding patterns and APIs, appear in both partitions.
- **Temporal leakage:** training data include code or fixes from after the test samples.

- **Train/test contamination:** test data were seen during training, directly or through pretraining corpora.

PrimeVul removes exact duplicates and splits its data chronologically, so all functions from one commit, including vulnerable/fixed pairs, stay in the same partition, but it does not remove near-duplicates [23].

#### 2.2.6 Lack of Executable Verification

Most vulnerability datasets provide labeled code without an environment in which to run it. Without one, a detector’s prediction cannot be checked against the program’s behavior, and a generated patch cannot be tested to see whether it removes the flaw. LLM-based detection, automated repair and agentic systems all need to run the vulnerable code and its fix [3].

The detection models themselves are often hard to reproduce. Nong et al. examined the artifacts of 55 deep learning-based vulnerability detection studies and found that only 14 tools (25.5%) were publicly available, and just 8 of them (14.5% overall) could be successfully executed [24]. In fuzzing research, Magma showed the value of executable ground truth by porting real bugs into real software and instrumenting them to record when each bug is reached and triggered [25]. ARVO and SecRepoBench bring a similar approach to vulnerability datasets, providing reproducible builds with proof-of-concept inputs for vulnerable and fixed versions [6, 10].

Section 4.2 maps each of these limitations to a quality dimension: context to CC, imbalance and type bias to VD, label noise to LV, negative-label evidence to ES and the Label Evidence Profile, leakage to DI, and executability to RE.

## 3 Related Work and Research Gap

### 3.1 Vulnerability Datasets and Benchmarks

This subsection analyzes vulnerability detection datasets and benchmarks identified in the study. Table 1 categorizes the surveyed resources into three groups: 13 dataset-only resources, 8 benchmark-only resources, and 11 combined dataset-and-benchmark resources. Years in Table 1 denote first public release (preprint or publication, whichever is earlier).

Table 1: Vulnerability Detection Datasets and Benchmarks (2012–2026)

| Name | Year | Category | Granularity & Primary Focus | Language & Coverage |
| --- | --- | --- | --- | --- |
| Big-Vul [5] | 2020 | Dataset | Function-level vulnerable code and commit fix diffs | C/C++ |
| CleanVul [18] | 2024 | Dataset | Function-level vulnerability dataset filtered via LLM noise reduction | 6 languages (Java, Python, C, C++, JS, C#) |
| CrossVul [26] | 2021 | Dataset | File-level paired commit file changes | Multi-language (40+) |
| CVEfixes [9] | 2021 | Dataset | Relational database linking CVEs across commit, file, and method levels | 27 languages (C/C++, Python, PHP, etc.) |
| D2A [27] | 2021 | Dataset | Function and trace-level differential static analysis labels | C/C++ |
| Devign [28] | 2019 | Dataset | Function-level C code represented as Joint Code Property Graphs (CPG) | C |
| DiverseVul [19] | 2023 | Dataset | Function-level vulnerable and non-vulnerable code pairs across diverse projects | C/C++ |
| Draper VDISC [29] | 2018 | Dataset | Function-level corpus labeled via static analysis tools | C/C++ |
| ICVul [16] | 2025 | Dataset | Commit-, file- and function-level, with vulnerability-contributing commits (VCCs) | C/C++ |
| Juliet & SARD [4, 30] | 2012 | Dataset | Synthetic and production file/micro-benchmark programs with known flaws | C/C++, Java, PHP, C# |
| MegaVul [31] | 2024 | Dataset | Function-level multi-representation dataset | C/C++ |

| Name | Year | Category | Granularity & Primary Focus | Language & Coverage |
| --- | --- | --- | --- | --- |
| | | | (AST, PDG, abstracted tokens) | |
| ReVeal [15] | 2020 | Dataset | Real-world function-level dataset curated from Chromium and Debian issue trackers | C/C++ |
| ReposVul [32] | 2024 | Dataset | Multi-granularity (Repository, File, Function, Line) inter-procedural trees | C, C++, Java, Python |
| CASTLE [33] | 2025 | Benchmark | Micro-benchmark suite (250 C files) and CASTLE score for SAST, FV, and LLMs | C |
| CVE-Bench [34] | 2025 | Benchmark | Interactive web application exploitation benchmark for AI agents | Web Applications |
| CyberSecEval [35] | 2023 | Benchmark | Security measurement suite evaluating LLM insecure code risk and attack compliance | Multi (8 languages) |
| JITVuL [36] | 2025 | Benchmark | Just-In-Time repository-level pairwise benchmark for code agents | C/C++ |
| SecLLMHolmes [37] | 2023 | Benchmark | Automated evaluation framework assessing LLMs across 8 investigative dimensions | C, Python |
| VulAgent [38] | 2025 | Benchmark | Multi-agent hypothesis validation and pre-sink defensive path verification framework | C/C++, Python |
| VulEval [39] | 2024 | Benchmark | Repository call graph and dependency prediction evaluation system | C/C++ |
| VulnBench [40] | 2026 | Benchmark | Function-level; standardized evaluation pipeline, threshold optimization (GHOST/grid search), multi-seed testing across transformer models | Mostly C/C++ |
| ARVO [6] | 2024 | Both | Reproducible executable vulnerability dataset paired with a patch-locator benchmark | C/C++ |
| CodeXGLUE [41] | 2021 | Both | Multi-task dataset collection (14 datasets) with a unified baseline evaluation suite | Multi (Java, C/C++, Python, C#) |
| JavaVulBench [42] | 2026 | Both | Method and line-level dataset paired with a unified multi-backend evaluation harness | Java |
| MONO/MONOLENS [14] | 2025 | Both | MONOLENS context dataset with the MONO multi-agent contextual extraction pipeline | C/C++, Java |
| PrimeVul [23] | 2024 | Both | De-duplicated function pairs with pairwise VD-Score evaluation guidelines | C/C++ |
| SCRBench [43] | 2026 | Both | Pre-commit Git sandbox working diffs and line-level immature vulnerability dataset paired with an agentic code review benchmark (AgenticSCR) | Multi-language (Python, JavaScript, TypeScript) |
| SeCodePLT [44] | 2024 | Both | 5,900-sample dataset paired with dynamic execution testing for code agents | Python, C/C++, Java |
| SecRepoBench [10] | 2025 | Both | Repository-level code completion tasks with developer unit and dynamic security tests | C/C++ |
| SecVulEval [45] | 2025 | Both | Statement-level flaw localization and context-enriched functions paired with a multi-agent LLM evaluation framework | C/C++ |
| VulBench [46] | 2023 | Both | CTF binaries and MAGMA bugs paired with a quantitative LLM benchmark pipeline | C/C++ |
| VulGate [47] | 2025 | Both | Function-level dataset paired with the VulGate+ cross-project test suite | C/C++ |

## 3.2 Granularity Levels of Vulnerability Datasets

Vulnerability datasets can be classified into four common representational levels: function, file, commit, and repository/application. Function-, file-, and repository-level representations capture contextual granularity, while commits and version history capture temporal granularity. Table 2 summarizes the different granularity levels.

At the function level, each vulnerability instance is a single function. This representation may omit the cross-function and cross-file dependencies needed to identify context-dependent vulnerabilities [3].

File-level datasets such as CrossVul [26] keep each complete source file, so declarations and global variables are available for data-flow and control-flow analysis. They require more computation and still miss dependencies that cross file boundaries [3].

Commit-level datasets such as CVEfixes [9] and ICVul [16] store the diff between the vulnerable and fixed versions with the commit hash, author, date and message. The commit history supports the study of vulnerability-introducing commits (VICs) and vulnerability-fixing commits (VFCs), although tracing a vulnerability back to the commit that introduced it remains difficult. ICVul [16] does so with the SZZ algorithm.

Repository- or application-level resources include complete projects, preserving multi-file dependencies, inter-procedural relationships and system-level context. Some also provide executable proof-of-concept (PoC) exploits for validation (e.g., ARVO [6]). This richer context allows more realistic analysis but greatly increases processing and benchmarking costs [3].

Function-level data remain useful for scalable ML/DL experiments, while repository-scale resources are increasingly relevant to LLM-based and agent-oriented analysis.

## 3.3 Trends Across the Corpus

The surveyed corpus shows an observable shift in the characteristics of vulnerability-detection resources.

Table 2: Dataset Granularity Levels

| Level | Unit of Analysis | Context Preserved | Typical Research Use | Examples |
| --- | --- | --- | --- | --- |
| Function | Individual function | Low–Moderate | ML/DL vulnerability classification | Big-Vul [5], Devign [28], PrimeVul [23], VulGate [47]. |
| File | Complete source file | Moderate–High | Context-aware vulnerability detection | CrossVul [26], Juliet [4]. |
| Commit | Code change/diff | Temporal and version context | Vulnerability introduction, evolution, and fixing | CVEfixes [9], ICVul [16], JITVuL [36]. |
| Repository / Application | Complete project/application | Very High | Inter-procedural, system-level, and agentic analysis | ReposVul [32], SecRepoBench [10], ARVO [6]. |

- **Context:** 7 of the 32 resources (21.9%) provide repository- or application-level context, all released in 2023 or later, yet 10 of the 24 assessed resources still keep isolated functions only (CC = 1).
- **Evidence:** Evidence shifts from synthetic, static, and commit-derived labels toward greater use of behavioral, executable, and remediation-oriented validation in more recent resources.
- **Executable validation:** 5 of the 32 (15.6%) validate vulnerabilities by execution, again all from 2023 or later.
- **Processing paradigm:** The assessed resources shift from predominantly ML/DL-oriented datasets toward increasing use of LLM- and agent-oriented repository-scale evaluation.
- **Provenance:** Recent resources link samples more consistently to commit hashes, CVE records and fixing patches. Among the 24 assessed resources, the mean Provenance Quality score rises from 3.7 for those released before 2023 to 4.5 for those released in 2023 or later (Table 7).

Within the 32 surveyed resources, there are 7 that provide clear repository- or application-level context (ReposVul, JITVuL, VulEval, SecRepoBench, SCRBench, CVE-Bench, and ARVO), while 5 incorporate explicit executable or dynamic vulnerability validation (ARVO, SecRepoBench, SeCodePLT, CVE-Bench, and VulBench). All of these were released in 2023 or later. Earlier resources (for example, Big-Vul, Draper VDISC, D2A, and CVEfixes) rely mainly on commit-derived or static-analysis labels for isolated functions, files, or commits. Repository context and dynamic execution verification appear only in more recent resources, although many recent datasets (for example, PrimeVul, MegaVul, ICVul, and VulGate) remain function-level without execution.

## 3.4 Research Gap

The study closest to ours is that of Croft et al. [7], who applied five ISO/IEC 25012 data-quality attributes (accuracy, uniqueness, consistency, completeness and currentness) to four function-level datasets (Big-Vul, Devign, D2A and Juliet) and measured their effect with LineVul. They found that 17–99% of samples were duplicates and 20–71% of labels in the real-world datasets were wrong, which inflated reported model performance.

VulDQAudit extends this assessment from four datasets to 24 resources, including repository-level, executable and agent-oriented resources released in 2023 or later. As Table 3 shows, it covers Croft et al.’s five attributes and adds four dimensions (evidence strength, provenance quality, vulnerability diversity and reproducibility/executability), which matter increasingly for execution-based and agent-driven vulnerability detection (SecRepoBench [10]). We assess quality from documented evidence with standardized rubrics rather than through manual sampling and experimental measurement. Working from published documentation allowed us to assess all 24 resources, and to rate provenance and label verification, which the data alone does not reveal. It is, however, less precise than direct measurement: an audit can show that 47.8% of labels are correct in CrossVul [19], while our rubric assigns only a score band (Table 6) and rates LV=1 for CrossVul (Table 7). Our framework also explicitly examines the reliability of negative-label evidence.

Table 3: Mapping of Croft et al.’s ISO/IEC 25012 Attributes to VulDQAudit Dimensions

| Croft et al. [7] | Interpretation | Framework | Mapping | Remarks |
| --- | --- | --- | --- | --- |
| Accuracy | Label Correctness | LV | Direct | Assesses correctness of vulnerability labels. |
| Uniqueness | Code Duplication | DI | Extended | DI additionally addresses temporal/repository splits and data contamination. |
| Consistency | Conflicting Labels | LV | Partial | Addresses contradictory labels assigned to identical code. |
| Completeness | Code Truncation | CC | Partial | Extends beyond truncated or empty functions to consider surrounding program context. |
| Currentness | Temporal Distribution | DI (temporal) | Partial | Addresses temporal characteristics and potential distribution drift. |
| Not covered | — | ES, PQ, VD, RE | New | Additional quality dimensions introduced in the proposed framework. |

Other studies have audited existing resources while creating new ones. ReVeal [15] showed that models trained on synthetic or otherwise unrealistic data perform poorly in realistic settings, and recommended datasets drawn from real-world projects. PrimeVul [23] measured label accuracy and leakage in popular datasets and showed that models performing well on existing benchmarks degrade substantially once these problems are corrected. These audits, however, are carried out as part of building a new resource [15, 23]. PrimeVul, for instance, audits label accuracy only in the datasets it compares against, chosen to expose the noise its own labeling method is designed to remove [23]. Their findings therefore cannot be compared directly across resources.

Recent surveys [3, 8] document recurring quality problems in vulnerability datasets. Duplicated code leaks test samples into training and inflates reported performance. Incorrect labels make evaluations unreliable. Class imbalance, narrow CWE coverage and poor reproducibility weaken model performance once deployed. The surveys catalogue datasets, summarize their known limitations and compare them on high-level features such as size and language coverage, but they do not audit each dataset against a common set of quality dimensions.

Nong et al. [48] classify 1,522 papers with an evidence ladder and identify challenges such as context loss from function slicing, train/test leakage and the gap between training and evaluation data. Their analysis identifies problems across the field but does not assign a score to any individual dataset, so a reader cannot tell how severely Big-Vul or PrimeVul is affected by each problem. VulDQAudit complements this landscape by turning these insights into a rubric-based quantitative scoring index applied to each resource. It extends these assessments by formally grading label evidence for both positive and negative labels, accounting for the asymmetry whereby unverified code is often wrongly treated as verified-safe.

Prior studies have measured data quality empirically for a few function-level datasets [7] and audited individual resources while building new ones [15, 23]. Others catalogue datasets with high-level feature comparisons [3, 8] or map dataset challenges in a qualitative, literature-wide taxonomy [48]. In the literature published up to 31 July 2026, and in concurrent work we found later, we did not find a study that scores individual datasets against a rubric across multiple dimensions, with each score traced to documented evidence. Nor did we find one that covers function-level, repository-level, executable and agent-oriented resources together, or that grades the evidence for negative labels separately from that for positive labels. We address both gaps: VulDQAudit scores each dataset on seven dimensions, and the Label Evidence Profile records how positive and negative labels are verified.

# 4 The VulDQAudit Framework

## 4.1 Label Evidence Profile

A binary vulnerability label does not indicate how the label was assigned or whether it was verified. To record the evidence supporting both positive and negative labels, we introduce the Label Evidence Profile:

$$\text{Label Evidence Profile} = (\text{Class}, \text{Evidence Source}, \text{Verification Level}).$$

Class denotes the assigned vulnerability label, such as vulnerable, non-vulnerable or a specific CWE category. Evidence Source records the basis for label assignment, such as CVE or CWE records, developer patches, static analysis, expert review, synthetic construction, proof-of-concept inputs, test cases or issue discussions. Verification Level is the highest of the six levels in Table 4 (0–5) that the label’s evidence reaches: Big-Vul’s positive labels, which rest on CVE-linked fixing commits, reach Level 2, whereas ARVO’s reach Level 5 because each vulnerability is reproduced and its fix confirmed by execution [6]. Even a high-level negative label has limited scope: in ARVO, a fixed version shows only that the proof-of-concept no longer triggers the crash, not that the code contains no other vulnerability.

## 4.2 Seven Quality Dimensions

The seven dimensions follow from the limitations in Section 2.2: Context Completeness (CC) from missing context (Section 2.2.1), Vulnerability Diversity (VD) from type bias (Section 2.2.2), Label Validity (LV) from label noise (Section 2.2.3), Evidence Strength (ES) from weak or unverified label evidence (Section 2.2.4), Dataset Independence (DI) from duplication and leakage (Section 2.2.5) and Reproducibility/Executability (RE) from the lack of executable verification (Section 2.2.6). Provenance Quality (PQ) is added because a label can be checked only if its source can be traced. The dimensions are rated separately because they can diverge within one resource: Juliet/SARD’s labels are correct by construction (LV = 5), but its synthetic templates give weak evidence and repeat across any split (ES = DI = 1). Table 5 lists each dimension’s core evidence and typical failure, and Table 6 its rating criteria.

Table 4: Evidence Levels Supporting Positive and Negative Vulnerability Labels

| Level | Evidence | Positive label | Negative label | Example resource |
| --- | --- | --- | --- | --- |
| 0 | Heuristic / construction | Heuristic or construction only | Random sampling, construction or no known record | Juliet [4] |
| 1 | Static analysis | Analyzer alert | No alert within the analyzer’s scope | Draper VDISC [29] |
| 2 | Historical records | CVE, advisory or fixing commit | Post-fix version, or no match in vulnerability records | Big-Vul [5], CVEfixes [9] |
| 3 | Human validation | Confirmed by expert review | None found within the review’s scope | Devign [28] |
| 4 | Behavioral validation | Execution reproduces the behavior | Execution does not reproduce the assessed behavior | VulBench (CTF and MAGMA entries) [46] |
| 5 | Exploit / remediation | Exploit works, or the fix confirms the flaw | A working exploit fails after a verified fix | ARVO [6], SeCodePLT [44] |

### 4.2.1 Label Validity (LV)

Label Validity (LV) rates how many of a dataset’s labels are correct, using measured label accuracy where it exists: at least 95% is High and below 50% is Low (Table 6). Both classes count, but where positive-label accuracy is reported separately, that figure is used, because positive labels decide which samples are treated as vulnerable. An audit that finds 25% of Big-Vul’s labels correct [19], for example, places Big-Vul at LV Low. Where label accuracy has been measured, by the authors or independently, LV is rated from the measured figure; where audits conflict, the lower figure is used. Where no accuracy has been measured, LV is rated on how dependable the construction process is, and expert verification without a reported accuracy figure is rated at most Medium–High. ICVul [16], for example, filters suspicious fixing commits but reports no accuracy figure, and is therefore rated Low–Medium (Table S1). Where non-vulnerable samples are the fixed versions of vulnerable ones and are confirmed by the same behavioral test, as in ARVO [6], where the reproducing input triggers the flaw before the fix but not after it, the same evidence supports both classes and LV is rated accordingly. Unlike Evidence Strength (ES), which evaluates the supporting evidence, LV focuses on label correctness.

### 4.2.2 Evidence Strength (ES)

Evidence Strength (ES) assesses the type of evidence behind each label and the share of samples it covers. Evidence sources include constructed instances, keyword heuristics and static-analysis alerts, CVE and patch records and expert review, behavioral reproduction and exploit or fix confirmation (Table 4). LV and ES are scored separately because a dataset can have accurate labels with weak evidence. LV and ES can vary in either direction: Juliet/SARD’s labels are correct but rest on construction alone (LV = 5, ES = 1), whereas Devign’s were reviewed by four researchers yet an audit finds only 24% correct (ES = 4, LV = 1).

### 4.2.3 Context Completeness (CC)

Many vulnerabilities can only be recognized by tracing how data reach a function from its callers or from shared state elsewhere in the program. Context Completeness (CC) measures how much of that surrounding code a dataset keeps for each sample, from an isolated function to the complete repository. PrimeVul [23], for example, provides each function on its own, without its file, callers or callees (CC = 1), whereas SCRBench [43] provides the full Git repository for every case (CC = 5). A low CC score is not a defect for tasks that classify single functions; it matters when the vulnerability depends on code outside the function, as 89% of those analyzed by the MONO authors do [14].

### 4.2.4 Provenance Quality (PQ)

To check a label, a researcher needs to trace each sample back to the commit, CVE and repository it came from, and to see how it was processed into the dataset. Provenance Quality (PQ) rates how far a dataset makes this possible. Draper VDISC names only its source collections, Debian and GitHub, and links no sample to a commit or CVE (PQ = 1) [29]. ICVul links every function to its file, commit, repository, CVE and CWE in a relational schema and releases a construction framework that can be re-run (PQ = 5) [16].

### 4.2.5 Dataset Independence (DI)

Dataset Independence (DI) covers the six forms of leakage in Section 2.2.5 and is judged across a dataset’s official splits or, where none are defined, from its de-duplication. Exact de-duplication alone, as in MegaVul [31], earns Low–Medium; High requires near-duplicate removal together with a split that keeps samples from the same project, CVE or commit in one partition (Table 6), and no assessed resource meets it. PrimeVul comes closest (DI = 4): it removes identical code and splits chronologically, keeping all functions from one commit together, but leaves near-duplicates in place [23]. Reported de-duplication can also fail on inspection: D2A de-duplicates its bug reports [27], yet Croft et al. measured 98% duplication in its function-level data (DI = 1) [7].

### 4.2.6 Vulnerability Diversity (VD)

Vulnerability Diversity (VD) rates breadth in projects, programming languages and CWE types, because a model tested on few of each gives little evidence of how it will perform elsewhere. Devign, with four C projects (only QEMU and FFmpeg released) and no recorded CWE types, is rated Low (VD = 1) [28]; Big-Vul, with 348 C/C++ projects and 91 CWE types, Medium (VD = 3) [5]; and CVEfixes, with 1,754 projects in 27 languages and 180 CWE types, High (VD = 5) [9]. VD rates breadth only; a broad dataset can still have unreliable labels, as CVEfixes shows (LV = 2).

### 4.2.7 Reproducibility/Executability (RE)

Reproducibility/Executability rates whether researchers can rebuild the experimental setup and, where needed, run the affected software to confirm the reported vulnerability and its fix, through compilation, tests, proof-of-concept inputs or containerized environments. This matters most for LLM-based and agentic systems, whose evaluation increasingly involves tool use, multi-step exploration and execution. Whereas ES rates whether behavioral or exploit evidence exists for the labels, RE rates whether another researcher can rebuild the environment and regenerate that evidence; RE is therefore not a measure of exploitability. Being able to rerun a paper’s experiments is not the same as being able to rerun its vulnerabilities. JavaVulBench [42] archives its data, model checkpoints and a Docker pipeline that reproduces its experiments, but the vulnerable projects cannot be built or the flaws triggered, so it is rated RE = 1. ARVO [6], by contrast, ships each case with a Docker environment, build scripts, a proof-of-concept input and both the vulnerable and fixed versions, and reproduces each one with a single command (RE = 5).

## 4.3 W-DQI and Assessment Algorithm

The seven dimensions are represented as a dataset-quality profile:

$$\mathrm{DQ}_i = \langle \mathrm{LV}_i, \mathrm{ES}_i, \mathrm{CC}_i, \mathrm{PQ}_i, \mathrm{DI}_i, \mathrm{VD}_i, \mathrm{RE}_i \rangle$$

The weights fall into three tiers (Table 5): 0.20 for LV and DI, 0.15 for ES and CC, and 0.10 for PQ, VD and RE. The last column of Table 5 gives the evidence behind each weight. The weights are our own choice, and Section 6.3 compares them with equal weighting.

We treat the seven-dimensional profile as the main description of a resource and W-DQI as a summary. Juliet/SARD, for example, has construction-verified labels (LV = 5) but weak evidence and independence (ES = 1, DI = 1), and ARVO scores 5 on every dimension except DI and VD. Resources with similar W-DQI can therefore have quite different weaknesses: ICVul and CleanVul both score 2.50, yet CleanVul is limited mainly by context (CC = 1) and ICVul by label validity (LV = 2).

Table 5: Dimensions, Weights with Their Basis, Core Evidence and Typical Failures

| Dim. | Question asked | Weight | Basis for weight | Core evidence | Typical failure |
| --- | --- | --- | --- | --- | --- |
| LV | Are positive and negative labels correct? | 0.20 | Label noise cuts precision by up to 80% [7] | Measured label accuracy (author or independent audit); labels correct by construction or confirmed by execution | High audited error rate; non-security edits labeled as fixes; no accuracy audit |
| ES | What evidence supports each label? | 0.15 | Labels should rest on verifiable evidence [48] | CVE or patch records; expert review; behavioral reproduction; exploit or fix confirmation | Commit keywords, static-analysis alerts or construction only; negative labels = absence of a finding |
| CC | Is enough code kept to judge each label? | 0.15 | Over 90% of functions depend on outside code [13] | Complete files or repository; callers, callees, globals; line-level patch diffs | Isolated functions without inter-procedural root causes |
| PQ | Can each sample be traced to its source and processing? | 0.10 | Sample traceability [3, 8] | CVE/CWE IDs, repository URLs, commit hashes; released processing scripts | Samples not linked to a commit or revision; processing undocumented |
| DI | Is train/test leakage prevented? | 0.20 | Removing duplicates lowers MCC by up to 81.7% [7] | Exact + near-duplicate removal; leakage-aware split (project, time or CVE) | Duplicates or near-duplicates across splits; random split |
| VD | How broad are projects, languages and CWE types? | 0.10 | Cross-project generalization [3, 8] | Project and language counts; CWE distribution | Few projects or one language; a few CWE families dominate |
| RE | Can vulnerabilities and fixes be rebuilt and tested? | 0.10 | Experimental repeatability [3, 48] | Build environments, containers, PoC inputs, tests | Static data only; no build scripts, dependencies or tests |
| Total | | 1.00 | | | |

To compare resources quantitatively, we map the ordinal ratings to a 5-point numerical scale:

$$\text{L} = 1, \text{L–M} = 2, \text{M} = 3, \text{M–H} = 4, \text{H} = 5.$$

We use two intermediate ratings, Low–Medium (L–M) and Medium–High (M–H), when the evidence meets all requirements of the lower level and some of the next, which corresponds to a Partial outcome in Algorithm 1 (Table S2). The five levels map to scores of 1 (Low), 2 (L–M), 3 (Medium), 4 (M–H) and 5 (High).

For resource $i$, the resulting numerical quality vector is therefore

$$\mathbf{q}_i = \langle q_{\text{LV},i}, q_{\text{ES},i}, q_{\text{CC},i}, q_{\text{PQ},i}, q_{\text{DI},i}, q_{\text{VD},i}, q_{\text{RE},i} \rangle, \; q_{d,i} \in \{1, 2, 3, 4, 5\}.$$

The corresponding weights are:

$$\text{LV} = 0.20, \text{DI} = 0.20, \text{ES} = 0.15, \text{CC} = 0.15, \text{RE} = 0.10, \text{PQ} = 0.10, \text{VD} = 0.10$$

Let $D = \{\text{LV}, \text{ES}, \text{CC}, \text{PQ}, \text{DI}, \text{VD}, \text{RE}\}$ represent the set of seven quality dimensions.

Table 6: Rating Criteria for Each Quality Dimension

| Dim. | Low (1) | Medium (3) | High (5) |
| --- | --- | --- | --- |
| LV | Audited accuracy < 50%; or no audit, with labels from unfiltered commits or static-analysis alerts | Audited accuracy 70–<85%; or no audit, with construction that filters out non-security changes | Audited accuracy ≥95%; or labels correct by construction or confirmed by execution, both classes |
| ES | Construction, keyword heuristics or static-analysis alerts only | CVE or patch record per sample; or two or more evidence types with sampled expert review | Execution evidence for every sample: behavior reproduced, or exploit and fix confirmed |
| CC | Isolated function or snippet (AST/PDG count as intra-function) | Complete source files; or function + cross-function context (callers, callees, globals) | Complete repository per sample |
| PQ | No per-sample link; source collections named only | Per-sample links (repository + commit or CVE, or a stable source ID; synthetic data: generation metadata); processing steps summarized | Per-sample links + released, re-runnable processing scripts |
| DI | No de-dup and no leakage-aware split; or high measured duplication | Near-duplicate filtering, duplicates identified and labeled, or exact de-dup + contamination controls; random or no split | Near-duplicate removal + leakage-aware split keeping related samples (project, CVE or commit) together |
| VD | Few projects in one language; CWE types few or unreported | Moderate projects or CWE types; or wide projects or languages with few or unreported CWEs | Wide projects and CWEs across several language families |
| RE | Static data only (collection, training or evaluation scripts do not count) | Build or trigger artifacts for some samples; or scripted state rebuild per sample | Every sample builds; flaw triggered; fix verified |

*Notes:* L–M (2) and M–H (4) are defined in Table S2. The wording matches the *Rule met* column of Table S1.

The weighted score for dataset $i$, termed the Weighted Dataset Quality Index (W-DQI), is therefore calculated as

$$
\begin{aligned}
\text{W-DQI}_i = {} & 0.20\, q_{\mathrm{LV},i} + 0.15\, q_{\mathrm{ES},i} + 0.15\, q_{\mathrm{CC},i} + 0.10\, q_{\mathrm{PQ},i} \\
& + 0.20\, q_{\mathrm{DI},i} + 0.10\, q_{\mathrm{VD},i} + 0.10\, q_{\mathrm{RE},i}.
\end{aligned}
$$

Here, $q_{d,i}$ is the score (1–5) that resource $i$ receives on dimension $d$ under the criteria in Table 6 and Table S2, and $D$ is the set of seven dimensions:

As the dimension weights sum to 1 ($\sum_{d \in D} w_d = 1$), W-DQI lies on the same 1–5 scale. We use it only as a summary metric; interpretation relies on the full seven-dimensional profile. The scoring process, from collecting documentation to assigning each rating, is shown in Figure 1 and given step by step in Algorithm 1.

For each resource $i$, we collected evidence from its primary publication, code repository, documentation and supporting artifacts, and from independent audits where these exist. When sources disagreed, we gave precedence to evidence we could verify directly (such as released code, commit links or executable exploits), then to independent audits, and only then to the authors’ own claims. For example, where an independent audit reported lower label accuracy than the original paper, we scored LV from the audit. We did not credit undocumented properties in scoring.

For each dimension $d \in D$, we judged the evidence $E_{d,i}$ against the Low, Medium and High criteria $R_d^L$, $R_d^M$ and $R_d^H$ in Table 6. The predicates MEETS, PARTIAL and EXCEEDS are judgments made by the assessor against the rubric, not automated checks. MEETS holds when the evidence satisfies a level’s requirements: one condition suffices where Table 6 lists alternatives (“or”), and all are needed where it lists cumulative conditions (“and”). PARTIAL holds when the evidence satisfies some of a level’s requirements but not all, and EXCEEDS holds when it goes beyond the Low criteria. Scores are assigned from the highest level downward, as in Algorithm 1:

$$q_{d,i} = Score = \begin{cases} 5 & \text{if } \text{M\small{EETS}}(E_{d,i}, R_d^H) \\ 4 & \text{if } \text{M\small{EETS}}(E_{d,i}, R_d^M) \land \text{P\small{ARTIAL}}(E_{d,i}, R_d^H) \\ 3 & \text{if } \text{M\small{EETS}}(E_{d,i}, R_d^M) \land \neg \text{P\small{ARTIAL}}(E_{d,i}, R_d^H) \\ 2 & \text{if } \text{E\small{XCEEDS}}(E_{d,i}, R_d^L) \land \text{P\small{ARTIAL}}(E_{d,i}, R_d^M) \\ 1 & \text{otherwise.} \end{cases}$$

For each resource $i$, the scoring record $T_i$ lists the evidence consulted, the score and its justification for every dimension; these records form Supplementary Table S1.

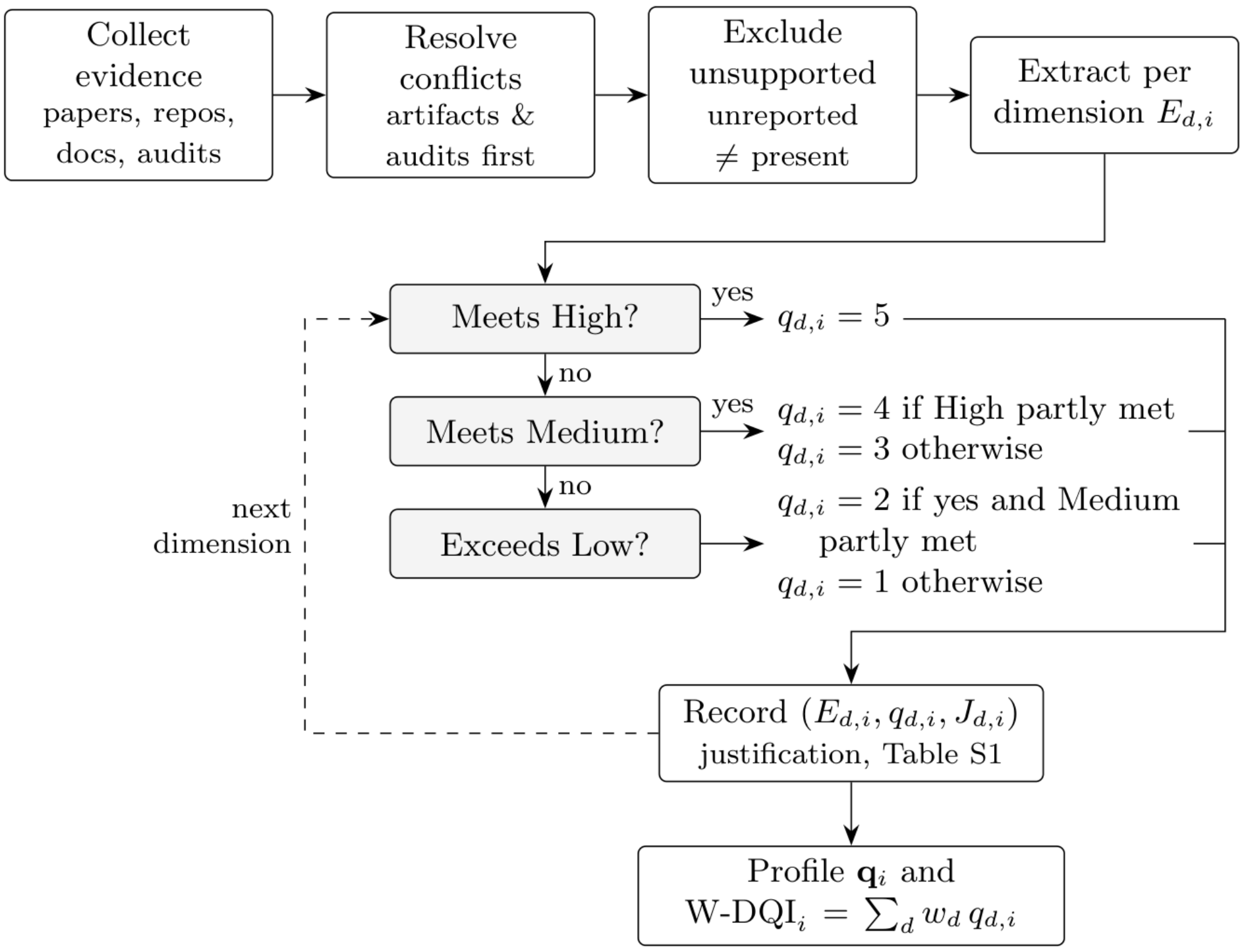

Figure 1: Evidence-Based Dataset Quality Assessment Procedure

## 4.4 Worked Example: ARVO and Big-Vul

We illustrate the scoring procedure (Algorithm 1) with two resources near opposite ends of Table 7: ARVO (W-DQI = 4.40), which ships each vulnerability with an executable environment and the full repository, and Big-Vul (W-DQI = 1.90), whose samples are single functions taken from CVE-linked fixing commits.

**High-scoring executable resource: ARVO [6]** ARVO meets the High criteria (score 5) on five dimensions. Its labels are confirmed by reproducing each crash (LV), and each PoC crash is paired with a verified fix (ES). It provides the complete project with build and runtime context (CC), records commit hashes, Docker environments and build metadata (PQ), and reproduces each case with a single containerized command (RE). It scores 3 on two dimensions. Duplicate crashes are identified, but path-distinct duplicates remain and the splits are not leakage-aware (DI). Its 6,138 vulnerabilities come from 311 projects, mostly in C/C++ (VD). Applying the weights gives:

$\text{W-DQI} = 0.20(5) + 0.15(5) + 0.15(5) + 0.10(5) + 0.20(3) + 0.10(3) + 0.10(5) = 4.40.$

**Algorithm 1** Evidence-Based Dataset Quality Assessment and W-DQI Computation

**Input:** Dataset i; evidence sources $S_i$; dimension rubrics $R = \{R_d\}_{d \in D}$; weights $\mathbf{w}$.

**Output:** Quality profile $\mathbf{q}_i$, W-DQI, and assessment record $T_i$.

```
ASSESS-DATASET(i, $S_i$, R, $\mathbf{w}$)
D = {LV, ES, CC, PQ, DI, VD, RE}
$E_i$ = COLLECT-EVIDENCE($S_i$)
$E_i$ = RESOLVE-CONFLICTS($E_i$)
$E_i$ = EXCLUDE-UNSUPPORTED($E_i$)
$T_i$ = ∅
for d ∈ D
    $E_{d,i}$ = EXTRACT($E_i$, d)
    h = MEETS($E_{d,i}$, $R_d^H$)
    m = MEETS($E_{d,i}$, $R_d^M$)
    $p_H$ = PARTIAL($E_{d,i}$, $R_d^H$)
    $p_M$ = PARTIAL($E_{d,i}$, $R_d^M$)
    $a_L$ = EXCEEDS($E_{d,i}$, $R_d^L$)
    if h
        $q_{d,i}$ = 5
    elseif m ∧ $p_H$
        $q_{d,i}$ = 4
    elseif m
        $q_{d,i}$ = 3
    elseif $a_L$ ∧ $p_M$
        $q_{d,i}$ = 2
    else $q_{d,i}$ = 1
    $J_{d,i}$ = JUSTIFY($E_{d,i}$, $q_{d,i}$, $R_d$)
    $T_i$ = $T_i$ ∪ {(d, $E_{d,i}$, $q_{d,i}$, $J_{d,i}$)}
$\mathbf{q}_i$ = $(q_{d,i})_{d \in D}$
$\text{W-DQI}_i$ = $\sum_{d \in D} w_d \, q_{d,i}$
return $\mathbf{q}_i$, $\text{W-DQI}_i$, $T_i$
```

**Lower-scoring function-level resource: Big-Vul [5]** Big-Vul scores 1 on four dimensions. Independent audits report label accuracy of 54.3% [7] and 25% [19], and under our conflict rule, the lower figure is used (LV). The paper on Big-Vul [5] reports neither de-duplication nor a split by repository or time (DI). Each sample is a single function extracted from a fixing commit, without the surrounding file or repository (CC), and no build or execution environment is provided (RE). It scores 3 on ES and VD and 5 on PQ. Each sample links to a CVE and its fixing commit, but no test or exploit confirms the label (ES). Each sample records its CVE, project and fixing commit, and the collection scripts are released (PQ). Its vulnerabilities cover 91 CWE types across 348 projects, mostly in C/C++ (VD). Applying the weights gives:

$$\text{W-DQI} = 0.20(1) + 0.15(3) + 0.15(1) + 0.10(5) + 0.20(1) + 0.10(3) + 0.10(1) = 1.90.$$

# 5 Methods and Materials

## 5.1 Corpus Selection and Evidence Sources

We did not aim to cover the literature exhaustively. Instead, we selected 32 widely used datasets and benchmarks for comparison on the seven dimensions. We searched the ACM Digital Library, IEEE Xplore, and arXiv on 20 August 2026 for vulnerability datasets and benchmarks published between 2012 and 31 July 2026, combining terms for software vulnerabilities with terms for datasets, benchmarks, repository-level analysis, executable validation, and agentic evaluation.

A publication was included if it (1) addressed software vulnerability detection and (2) contributed a vulnerability dataset or benchmark and documented its construction, labeling evidence, or evaluation. Publications addressing unrelated topics or proposing detection models without contributing a dataset or benchmark were excluded. The unit of analysis is the resource rather than the publication; resources described across multiple papers were consolidated once, yielding 32 resources: 13 dataset-only resources, 11 combined dataset-and-benchmark resources, and 8 benchmark-only resources (Table 1).

The seven-dimensional quality assessment is applied to the 24 resources containing an identifiable underlying dataset (the 13 dataset-only and 11 combined resources). The 8 benchmark-only resources (CASTLE, CVE-Bench, CyberSecEval, JITVuL, SecLLMHolmes, VulAgent, VulEval, and VulnBench) catalogued in Section 3.1 are not scored because benchmark protocol design and evaluation lie outside the scope of this study.

## 5.2 Assessment Procedure and Assumptions

We applied Algorithm 1 to the 24 dataset-bearing resources, using the evidence and conflict rules of Section 4.3. The first author rated every resource on all seven dimensions and recorded the supporting evidence in Table S1; the second author reviewed a sample of these ratings against the recorded evidence.

Each dimension is scored independently using the 1–5 ordinal rubric (Table 6) to form a quality profile $\mathbf{q}_i$ and is summarized through the Weighted Dataset Quality Index ($\text{W-DQI}_i$).

The assessment is subject to the following assumptions and limitations:

- **Purposive Scope:** It follows a structured purposive review rather than a full systematic-review protocol such as PRISMA, so it does not claim complete coverage of the literature.
- **Documentation and Audit Reliance:** The scores rely mainly on evidence published by resource authors: independent label audits exist only for Big-Vul [7, 19, 23], CodeXGLUE [7, 23], CrossVul [19, 23], CVEfixes [19, 23], D2A [7], Devign [7, 23], and Juliet [7]. All seven audited resources were released before 2023, whereas newer resources are scored on their authors’ own documentation.
- **Evolving Recent Resources:** Several recent resources, including ARVO, SecRepoBench, and JavaVulBench, are still evolving, and their data and documentation may change after the review cutoff.
- **Scale and Weight Assumptions:** The numerical scheme treats the five ordinal levels (Low, L–M, Medium, M–H and High) as equally spaced and uses weights chosen by the authors; neither choice was tested by experiment or expert elicitation. Section 6.3 tests one alternative, equal weights, and finds Spearman’s $\rho = 0.99$ between the two rankings.
- **Rater Calibration:** The ratings reflect the authors’ judgment, and no inter-rater reliability study has been run. One rating level in a single dimension moves W-DQI by 0.10 (PQ, VD, RE), 0.15 (ES, CC) or 0.20 (LV, DI), so a gap of 0.20 or less between two resources can come from one rating decision.

# 6 Results and Discussion

## 6.1 W-DQI Scores and Rankings

Across the 24 resources in Table 7, W-DQI ranges from 1.60 (Draper VDISC) to 4.40 (ARVO). The table also gives an equal-weighted index (DQI), in which each dimension carries a weight of 1/7, for the comparison in Section 6.3. Supplementary Table S1 records the evidence and the rule behind every score. The top four resources (ARVO, SecRepoBench, SeCodePLT and ReposVul) provide repository-level context, executable validation, or both, whereas the bottom five (Big-Vul, Devign, ReVeal, CodeXGLUE and Draper VDISC) are function-level resources with commit-derived or static-analysis labels. Resources released from 2023 onward score higher on every dimension, with a mean W-DQI of 3.14 against 2.06 for earlier resources. The largest gap is in Label Validity (mean 3.5 versus 1.6), and Provenance Quality rises from 3.7 to 4.5, consistent with the trend noted in Section 3.3.

Across the corpus, RE is the weakest dimension (mean 1.8), with 15 of the 24 resources scoring 1, followed by DI (mean 1.9), where 12 resources score 1 and only PrimeVul and JavaVulBench reach 4. PQ is the strongest dimension (mean 4.2).

Table 7: Dimension Scores, W-DQI and DQI for the 24 Assessed Resources

| Resource | LV | ES | CC | PQ | DI | VD | RE | W-DQI | DQI | Rank |
| --- | --- | --- | --- | --- | --- | --- | --- | --- | --- | --- |
| ARVO [6] | 5 | 5 | 5 | 5 | 3 | 3 | 5 | 4.40 | 4.43 | 1 |
| SecRepoBench [10] | 5 | 5 | 5 | 4 | 3 | 3 | 5 | 4.30 | 4.29 | 2 |
| SeCodePLT [44] | 5 | 5 | 3 | 3 | 3 | 4 | 5 | 4.00 | 4.00 | 3 |
| ReposVul [32] | 4 | 3 | 5 | 5 | 1 | 5 | 2 | 3.40 | 3.57 | 4 |
| SCRBench [43] | 4 | 4 | 5 | 4 | 1 | 3 | 3 | 3.35 | 3.43 | 5 |
| PrimeVul [23] | 4 | 3 | 1 | 5 | 4 | 4 | 1 | 3.20 | 3.14 | 6 |
| MONO/MONOLENS [14] | 4 | 3 | 4 | 5 | 2 | 3 | 1 | 3.15 | 3.14 | 7 |
| JavaVulBench [42] | 2 | 3 | 3 | 5 | 4 | 4 | 1 | 3.10 | 3.14 | 8 |
| VulBench [46] | 4 | 4 | 3 | 4 | 1 | 3 | 3 | 3.05 | 3.14 | 9 |
| SecVulEval [45] | 3 | 3 | 3 | 5 | 2 | 4 | 1 | 2.90 | 3.00 | 10 |
| VulGate [47] | 3 | 3 | 1 | 5 | 3 | 4 | 1 | 2.80 | 2.86 | 11 |
| Juliet & SARD [4, 30] | 5 | 1 | 3 | 3 | 1 | 4 | 2 | 2.70 | 2.71 | 12 |
| CVEfixes [9] | 2 | 3 | 3 | 5 | 1 | 5 | 1 | 2.60 | 2.86 | 13 |
| ICVul [16] | 2 | 3 | 3 | 5 | 1 | 4 | 1 | 2.50 | 2.71 | 14 |
| CleanVul [18] | 4 | 3 | 1 | 5 | 1 | 3 | 1 | 2.50 | 2.57 | 14 |
| CrossVul [26] | 1 | 3 | 3 | 5 | 1 | 5 | 1 | 2.40 | 2.71 | 16 |
| MegaVul [31] | 1 | 3 | 1 | 5 | 2 | 4 | 1 | 2.20 | 2.43 | 17 |
| D2A [27] | 1 | 2 | 4 | 5 | 1 | 2 | 2 | 2.20 | 2.43 | 17 |
| DiverseVul [19] | 2 | 3 | 1 | 3 | 2 | 4 | 1 | 2.20 | 2.29 | 17 |
| Big-Vul [5] | 1 | 3 | 1 | 5 | 1 | 3 | 1 | 1.90 | 2.14 | 20 |
| Devign [28] | 1 | 4 | 1 | 3 | 1 | 1 | 2 | 1.75 | 1.86 | 21 |
| ReVeal [15] | 1 | 3 | 1 | 3 | 2 | 1 | 1 | 1.70 | 1.71 | 22 |
| CodeXGLUE [41] | 1 | 4 | 1 | 3 | 1 | 1 | 1 | 1.65 | 1.71 | 23 |
| Draper VDISC [29] | 1 | 1 | 1 | 1 | 3 | 3 | 1 | 1.60 | 1.57 | 24 |
| Mean | 2.8 | 3.2 | 2.6 | 4.2 | 1.9 | 3.3 | 1.8 | 2.73 | 2.83 | – |

## 6.2 Quality Profiles

Several pairs in Table 7 have close W-DQI scores but different profiles. ICVul and CleanVul both score 2.50, yet CleanVul’s labels are rated LV = 4 and its samples are isolated functions (CC = 1), whereas ICVul keeps complete source files (CC = 3) with labels rated LV = 2. PrimeVul (3.20) and SCRBench (3.35) differ in opposite directions on two dimensions: DI = 4 and CC = 1 for PrimeVul, CC = 5 and DI = 1 for SCRBench. A study of repository-level reasoning would therefore favour SCRBench, and one that needs a leakage-controlled test split would favour PrimeVul, although their aggregate scores differ by only 0.15. ReposVul combines three scores of 5 (CC, PQ and VD) with DI = 1.

## 6.3 Comparison with Equal Weighting

Under equal weights (DQI, Section 6.1) the corpus mean is 2.83, against 2.73 for W-DQI. CrossVul moves most, from 2.40 to 2.71, because its two scores of 5 (PQ and VD) fall in dimensions that W-DQI weights at 0.10, while its two scores of 1 (LV and DI) fall in dimensions weighted at 0.20. CVEfixes rises from 2.60 to 2.86 for the same reason. The first five places are identical under both schemes (ARVO, SecRepoBench, SeCodePLT, ReposVul and SCRBench), Draper VDISC is last under both (1.57 and 1.60), and Spearman’s $\rho$ between the two rankings is 0.99. We tested only these two weightings, so a full sensitivity analysis is left for future work.

## 6.4 Priorities for Future Benchmarks

Two trade-offs run through the results. Juliet/SARD’s labels are correct by construction (LV = 5) yet rest on no independent evidence (ES = 1), whereas Big-Vul uses production code and independent audits find only 25–54.3% of its labels correct [7, 19, 23]. Size and validation trade off in the same way: DiverseVul [19] has 18,945 vulnerable functions and scores LV = 2, while ARVO [6] validates each of its 6,138 vulnerabilities by building the project and running a proof-of-concept input (LV = 5). Table 8 lists five priorities for future benchmarks, with the evidence for each from this study and a resource that already shows the practice.

# 7 Conclusion

We scored the 24 dataset-bearing resources in a 32-resource corpus on seven dimensions with VulDQAudit and combined the scores into the Weighted Dataset Quality Index (W-DQI), which ranges from 1.60 (Draper VDISC) to 4.40 (ARVO). The four highest-ranked resources, ARVO, SecRepoBench, SeCodePLT and ReposVul, provide repository-level context, executable validation or both, while the five lowest are function-level datasets labeled from commits or static-analysis alerts. RE (mean 1.8) and DI (mean 1.9) are the weakest dimensions, and the ranking holds under equal weights (Spearman’s $\rho$ = 0.99). PrimeVul (3.20) and SCRBench (3.35) score close together for opposite reasons, DI = 4 with CC = 1 against CC = 5 with DI = 1, so a user choosing between them should compare their profiles in Table 7. We also introduced the Label Evidence Profile (Class, Evidence Source, Verification Level) to record how positive and negative labels are substantiated.

Mean PQ rises from 3.7 for the 9 resources released before 2023 to 4.5 for the 15 released in 2023 or later (release years from Table 1). All four resources that ship the complete repository (CC = 5) and all three that confirm every vulnerability by execution (RE = 5) also date from 2023 or later. Even so, 15 of the 24 resources cannot reproduce any of their vulnerabilities (RE = 1) and 12 report no measure against train–test leakage (DI = 1), while 12 have labels rated LV $\leq$ 2 and 10 keep only isolated functions (CC = 1). The five priorities in Section 6.4 follow from these counts, and the two weakest dimensions, executable verification and leakage-aware splitting, are the most urgent.

Table 8: Priorities for Future Vulnerability Benchmarks

| Priority (dimensions) | Evidence in this study | Practice already shown |
| --- | --- | --- |
| 1. Verifiable labels for both classes (LV, ES) | 12 of 24 resources rated LV $\leq$2; only 3 confirm every label by execution (ES = 5) | Remove non-security changes before labeling: VulSifter raised correctness from 28.7% to 90.6% [18]; ESC screens suspicious commits [16]; NVDCheck reaches 92% [23]. Record a Label Evidence Profile for negative labels |
| 2. Independence and traceability (DI, PQ) | DI mean 1.9, the second-lowest dimension; 12 resources DI = 1; none rated High | Exact + near-duplicate removal with project-disjoint or chronological splits [23, 42]; per-sample commit and CVE links so related samples stay in one split |
| 3. Context for the intended task (CC) | 10 resources keep isolated functions only (CC = 1); 4 ship the complete repository | Retrieve callers and definitions from the repository, as MONOLENS does [14] |
| 4. Executable verification (RE) | RE mean 1.8, the lowest dimension; 15 resources RE = 1; 3 rated High | Container, build scripts, PoC input and vulnerable and fixed versions per case, run with one command, as in ARVO [6] |
| 5. Broader coverage and richer tasks (VD) | 15 of 24 resources cover only or mainly C/C++ | More languages and flaw types; tasks beyond binary labels, such as statement-level localization [45] and patch location [6] |

Since the scores rely on published documentation and our own ratings, independent ratings by two or more assessors are needed to establish rubric reliability, with agreement measured by weighted Cohen’s $\kappa$ for two raters or Krippendorff’s $\alpha$ for two or more. The dimension weights should also be calibrated empirically.

# Supplementary Material

Table S1: Evidence and Rating Justification Matrix

| Resource | Dim. | Evidence Observed | Score | Rule met | Missing for next level |
|---|---|---|---|---|---|
| Big-Vul [5] | LV | Functions changed by CVE-linked fixing commits labeled vulnerable; audited label accuracy only 25%–54.3% [7, 19]. | 1 (L) | 25% [19] < 50% [7]; lower audit used | ≥50% or partial filter (L–M) |
| | ES | Per label: CVE record, fixing commit, repository, code before and after the fix [5]. | 3 (M) | CVE + patch per sample | Expert review of all samples, or partial execution (M–H) |
| | CC | Isolated function (pre- or post-fix); no file, callers or callees [5]. | 1 (L) | Isolated function only | Partial cross-function context (L–M) |
| | PQ | Per sample: CVE, CWE, project, fixing commit, references, changed files (pre-/post-fix versions). Collection described; scripts released [5]. | 5 (H) | Per-sample links + released scripts | – |
| | DI | No de-duplication; no leakage-aware split (repository or time) [5]. | 1 (L) | No de-dup; no leakage-aware split | Exact de-dup or low measured duplication (L–M) |
| | VD | 3,754 vulnerabilities; 348 C/C++ GitHub projects; 91 CWE types [5]. | 3 (M) | Moderate projects and CWEs; one family | Wide projects and CWEs (M–H) |
| | RE | Dataset and collection scripts public; no build environment, PoC or trigger input [5]. | 1 (L) | Static data; scripts collect only | Compilable code or partial state rebuild (L–M) |
| CleanVul [18] | LV | VulSifter (heuristic filtering + LLM analysis) removes non-security changes; authors’ review of 487 random changes: 90.6% of retained functions genuinely vulnerable [18]. | 4 (M–H) | 90.6% in 85–<95% | ≥95% audited, or execution-confirmed (H) |
| | ES | Per label: fixing commit, its message, function before and after the fix; authors reviewed a sample of 487 changes [18]. | 3 (M) | Patch per sample + sampled review | Expert review of all samples, or partial execution (M–H) |
| | CC | Isolated function paired with its fixed version; no file, callers or callees [18]. | 1 (L) | Isolated function only | Partial cross-function context (L–M) |
| | PQ | Per sample: repository, commit hash, commit message (from 5,352,105 commits in 127,063 GitHub repositories). LLM + heuristic pipeline detailed; dataset and construction code released [18]. | 5 (H) | Per-sample links + released pipeline | – |
| | DI | No de-duplication or leakage-aware split; authors’ experiments use a random 70:15:15 split [18]. | 1 (L) | No de-dup; random split | Exact de-dup or low measured duplication (L–M) |
| | VD | 127,063 GitHub repositories; six languages (Java, Python, C, C++, JavaScript, C#); CWE types not reported [18]. | 3 (M) | Wide projects and languages; CWEs unreported | Reported, wide CWE coverage (M–H) |
| | RE | Dataset, construction code and VulSifter prompts on GitHub; no build environment, PoC or trigger input [18]. | 1 (L) | Static data; code builds dataset only | Compilable code or partial state rebuild (L–M) |
| CrossVul [26] | LV | Files changed by CVE-linked security patches: vulnerable pre-fix, non-vulnerable post-fix; audited label accuracy 47.8% [19]. | 1 (L) | 47.8% [19] < 50% | ≥50% or partial filter (L–M) |
| | ES | Per label: NVD CVE record, CWE, GitHub fixing commit with message, patch [26]. | 3 (M) | CVE + patch per sample | Expert review of all samples, or partial execution (M–H) |
| | CC | Complete source file paired with its patched version; full repository not included [26]. | 3 (M) | Complete source files | Cross-file or repository-retrieved context (M–H) |

| Resource | Dim. | Evidence Observed | Score | Rule met | Missing for next level |
| --- | --- | --- | --- | --- | --- |
| | PQ | Per file: GitHub repository URL, commit ID, filename, commit message, CVE, CWE. Mining code released on Zenodo [26]. | 5 (H) | Per-sample links + released code | – |
| | DI | Paired vulnerable/fixed files; no de-duplication; no official train/test split [26]. | 1 (L) | No de-dup; no split | Exact de-dup or low measured duplication (L–M) |
| | VD | 5,131 CVEs; 1,675 repositories; 40+ languages; 168 CWE types [26]. | 5 (H) | Wide projects, CWEs, 40+ languages | – |
| | RE | Dataset and mining code on Zenodo; no build environment, PoC or trigger input [26]. | 1 (L) | Static data; code mines only | Compilable code or partial state rebuild (L–M) |
| CVEfixes [9] | LV | Functions changed by fixing commits linked to NVD CVE records labeled vulnerable; audited label accuracy 51.7% [19]. | 2 (L–M) | 51.7% [19] in 50–<70% | 70–<85% or full non-security filter (M) |
| | ES | Per label: NVD CVE record (with CWE, CVSS), fixing commit, code before and after the fix [9]. | 3 (M) | CVE + patch per sample | Expert review of all samples, or partial execution (M–H) |
| | CC | Complete files before and after each fix, with changed methods and diffs; full repository not included [9]. | 3 (M) | Complete source files | Cross-file or repository-retrieved context (M–H) |
| | PQ | Per sample: CVE, CWE and CVSS linked to repository, fixing commit (author, date, message), changed files and methods. Open-source tool documents every step and re-runs the collection [9]. | 5 (H) | Per-sample links + re-runnable tool | – |
| | DI | No de-duplication; no leakage-aware split (repository or time) [9]. | 1 (L) | No de-dup; no leakage-aware split | Exact de-dup or low measured duplication (L–M) |
| | VD | 1,754 projects; 27 languages; 180 CWE types [9]. | 5 (H) | Wide projects, CWEs, 27 languages | – |
| | RE | Mining scripts, SQL dumps (Zenodo) and database schema public; no build environment, PoC or trigger input [9]. | 1 (L) | Static data; scripts mine only | Compilable code or partial state rebuild (L–M) |
| D2A [27] | LV | Manual review of a sample: 53% of labels correct overall; only 41% of positive labels agreed with reviewers [27]. | 1 (L) | Positive labels 41% < 50% | ≥50% or partial filter (L–M) |
| | ES | Positive label when a static-analyzer alert disappears after a commit; refined by commit-message and history heuristics; a sample reviewed manually [27]. | 2 (L–M) | Analyzer labels + heuristics + sampled review | CVE/patch record per sample (M) |
| | CC | Analyzer’s inter-procedural bug trace + bodies of the functions along it; complete repository not consistently provided [27]. | 4 (M–H) | Cross-function trace context | Complete repository per sample (H) |
| | PQ | Per example: project, commit IDs before/after the change, commit URL, changed code, function location. Differential-analysis pipeline detailed and released [27]. | 5 (H) | Per-sample links + released pipeline | – |
| | DI | Bug reports de-duplicated by normalized hash; 80:10:10 splits within each project; a later study measured 98% duplication in the function-level data [7, 27]. | 1 (L) | Measured duplication 98% [7] | Exact de-dup or low measured duplication (L–M) |
| | VD | C projects (OpenSSL, FFmpeg, libav, httpd, NGINX, libtiff); labels limited to analyzer-reported issue types [27]. | 2 (L–M) | Six projects; issue types not CWEs | Moderate projects or CWE types (M) |
| | RE | Per example: compiler arguments + codebase link (partial rebuild); no | 2 (L–M) | Partial rebuild; no trigger | Build/trigger artifacts for some samples |

| Resource | Dim. | Evidence Observed | Score | Rule met | Missing for next level |
|---|---|---|---|---|---|
| | | build environment, PoC or trigger input [27]. | | | (M) |
| Devign [28] | LV | Security experts manually labeled functions from vulnerability-related commits (QEMU, FFmpeg); audited label accuracy 24.0% [23] and 80% [7]. | 1 (L) | 24.0% [23] < 50%; lower audit used | ≥50% or partial filter (L–M) |
| | ES | Four security researchers labeled every function; two rounds with cross-verification; about 600 person-hours [28]. | 4 (M–H) | Expert review of every sample | Execution evidence for every sample (H) |
| | CC | Isolated C function as a code-property graph; no file or cross-function context [28]. | 1 (L) | Isolated function; graph is intra-function | Partial cross-function context (L–M) |
| | PQ | Per released function: project, commit ID; only QEMU and FFmpeg subsets public. Extraction summarized; no extraction code released [28]. | 3 (M) | Per-sample commit links; steps summarized | Detailed processing description (M–H) |
| | DI | Data shuffled; random training/validation split; no de-duplication reported [28]. | 1 (L) | No de-dup; random split | Exact de-dup or low measured duplication (L–M) |
| | VD | C functions from four projects (Linux, QEMU, Wireshark, FFmpeg); only QEMU and FFmpeg released; no CWE types recorded [28]. | 1 (L) | Two released projects; no CWEs | More projects or issue types (L–M) |
| | RE | QEMU and FFmpeg data public; graph construction described; no build environment, PoC or trigger input [28]. | 2 (L–M) | Commit IDs allow partial state rebuild | Build/trigger artifacts for some samples (M) |
| DiverseVul [19] | LV | Fixing commits from 29 security issue trackers, filtered by commit-message keywords and manual review of large commits. Authors’ review of 50 random vulnerable functions: 60% of labels correct [19]. | 2 (L–M) | 60% in 50–<70% | 70–<85% or full non-security filter (M) |
| | ES | Per label: fixing commit with diff, issue description; authors reviewed a sample of 50 labels [19]. | 3 (M) | Patch + issue per sample + sampled review | Expert review of all samples, or partial execution (M–H) |
| | CC | Isolated C/C++ function; no file, callers or callees [19]. | 1 (L) | Isolated function only | Partial cross-function context (L–M) |
| | PQ | Per vulnerable function: project and fixing-commit URL (missing for a few commits). Steps outlined (crawl issue trackers, extract fixing commits, clone projects, extract functions); only function-parsing code released [19]. | 3 (M) | Per-sample commit links; steps outlined | Detailed processing description (M–H) |
| | DI | Exact MD5 de-duplication; no normalization or near-duplicate detection. No official split; authors note possible pretraining and clone-based contamination [19]. | 2 (L–M) | Exact de-dup only; no split | Near-duplicate filtering (M) |
| | VD | 18,945 vulnerable and 330,492 non-vulnerable C/C++ functions; 797 projects; 150 CWE types (16,109 vulnerable functions carry a CWE label) [19]. | 4 (M–H) | Wide projects and CWEs; one family | Several language families (H) |
| | RE | Data, function-parsing code and fine-tuning scripts on GitHub; no build environment, PoC or trigger input [19]. | 1 (L) | Static data; code parses and trains only | Compilable code or partial state rebuild (L–M) |
| Draper VDISC [29] | LV | Debian and GitHub functions labeled from Clang, Cppcheck and Flawfinder alerts; security researchers mapped each alert type to a CWE and to the | 1 (L) | No audit; static-analysis labels | ≥50% or partial filter (L–M) |

| Resource | Dim. | Evidence Observed | Score | Rule met | Missing for next level |
| --- | --- | --- | --- | --- | --- |
| | | vulnerable or non-vulnerable class. No accuracy audit [29]. | | | |
| | ES | Labels from static-analyzer rules only; no fixing patches, expert review or dynamic confirmation [29]. | 1 (L) | Static-analysis alerts only | Commit history or sampled review (L–M) |
| | CC | Isolated C/C++ function; no file, callers or callees [29]. | 1 (L) | Isolated function only | Partial cross-function context (L–M) |
| | PQ | Sources: Debian packages and GitHub projects; no sample linked to a commit, CVE or source revision [29]. | 1 (L) | Source collections named only | Links for some samples (L–M) |
| | DI | Duplicates removed before splitting (lexed token sequences + compile-level feature vectors); random 80:10:10 split, not by project or time [29]. | 3 (M) | Near-duplicate removal; random split | Leakage-aware split (M–H) |
| | VD | About 1.27 million C/C++ functions (Debian, GitHub); 5 CWE groups derived from static-analysis alerts [29]. | 3 (M) | Wide projects; 5 CWE groups | Wide projects and CWEs (M–H) |
| | RE | Labeled data public; preprocessing documented; no build environment, PoC or trigger input [29]. | 1 (L) | Static data only | Compilable code or partial state rebuild (L–M) |
| ICVul [16] | LV | 4,327 CVE-linked fixing commits (C/C++, GitHub); every function changed by a retained commit labeled vulnerable. Eliminate Suspicious Commit (ESC) removes 462 commits (9.6%) and 23.8% of functions. No accuracy audit [16]. | 2 (L–M) | Commit-level filter only; no audit | 70–<85% or full non-security filter (M) |
| | ES | Labels from NVD CVE records, CWE IDs and linked fixing commits; vulnerability-contributing commits traced with SZZ. No expert review or behavioral confirmation [16]. | 3 (M) | CVE + patch per sample | Expert review of all samples, or partial execution (M–H) |
| | CC | Complete files before and after each fix, with all modified functions; full repository not included [16]. | 3 (M) | Complete source files | Cross-file or repository-retrieved context (M–H) |
| | PQ | Five linked tables (repository, CVE-to-commit mapping, commit, file, function): CVE, CWE, repository, commit hashes, pre-/post-fix versions. Construction framework and filtering published and re-runnable [16]. | 5 (H) | Per-sample links + re-runnable framework | – |
| | DI | No de-duplication; no train/test split [16]. | 1 (L) | No de-dup; no split | Exact de-dup or low measured duplication (L–M) |
| | VD | 15,396 functions (6,276 vulnerable); 807 C/C++ repositories; 146 CWE types [16]. | 4 (M–H) | Wide projects and CWEs; one family | Several language families (H) |
| | RE | Collection framework re-runs to regenerate the dataset; no build environment, PoC or trigger input [16]. | 1 (L) | Static data; framework regenerates data only | Compilable code or partial state rebuild (L–M) |
| Juliet & SARD [4, 30] | LV | Juliet: synthetic cases with known flaw locations, each paired with a flaw-free version. SARD: flawed and fixed cases (synthetic, flaw-injected, production code) with defect location. Audit: 100% label accuracy for Juliet [4, 7, 30]. | 5 (H) | Correct by construction, both classes | – |
| | ES | Juliet: each case generated from a documented flaw specification. SARD: adds NIST static-analysis tool evaluation (SATE) results [4, 30]. | 1 (L) | Construction + static-analysis results only | Commit history or sampled review (L–M) |

| Resource | Dim. | Evidence Observed | Score | Rule met | Missing for next level |
| --- | --- | --- | --- | --- | --- |
| | CC | Juliet: complete single- or multi-file synthetic cases, with control- and data-flow variants. SARD: small synthetic functions to 7,000+ full-size production applications [4, 30]. | 3 (M) | Complete files; mostly small programs | Cross-file or repository-retrieved context (M–H) |
| | PQ | Juliet: file names encode target CWE and flaw type. SARD: per-case metadata, incl. CWE, in a structured XML record [4, 30]. | 3 (M) | Generation metadata (synthetic route) | Detailed processing description (M–H) |
| | DI | Juliet: no predefined splits or clone filtering; templates repeat across flow variants. SARD: real-world software combined with synthetic suites sharing templates heavily [4, 30]. | 1 (L) | No de-dup; template repetition | Exact de-dup or low measured duplication (L–M) |
| | VD | Juliet: 181 CWE types, C/C++ and Java. SARD: 150 CWE types, five languages (C, C++, Java, PHP, C#); synthetic, flaw-injected and production code [4, 30]. | 4 (M–H) | Many CWEs and languages; few real projects | Wide real-world project coverage (H) |
| | RE | Juliet: build files provided and cases compile; no execution environment or trigger inputs. SARD: cases browsable and downloadable via the NIST SAMATE portal [4, 30]. | 2 (L–M) | Cases compile; no trigger | Build/trigger artifacts for some samples (M) |
| MegaVul [31] | LV | Functions changed by a fixing commit: vulnerable pre-fix; fixed versions and unchanged functions non-vulnerable. Non-security changes not filtered; no accuracy audit [31]. | 1 (L) | No audit; unfiltered commits | ≥50% or partial filter (L–M) |
| | ES | Per label: NVD advisory + fixing-commit diff (9,019 commits in total) [31]. | 3 (M) | CVE + patch per sample | Expert review of all samples, or partial execution (M–H) |
| | CC | Isolated function with code changes, AST and PDG; no file or cross-function context [31]. | 1 (L) | Isolated function; AST/PDG intra-function | Partial cross-function context (L–M) |
| | PQ | Per sample: NVD record linked to Git commit (hash, message) and pre-/post-fix versions, across 28 hosting services. Collection described; scripts released [31]. | 5 (H) | Per-sample links + released scripts | – |
| | DI | Exact de-duplication (identical commit hashes, duplicate multi-CVE references, identical non-vulnerable functions); functionally similar near-duplicates across branches remain [31]. | 2 (L–M) | Exact de-dup only; no split | Near-duplicate filtering (M) |
| | VD | 17,380 vulnerabilities; 992 C/C++ repositories; 169 CWE types disclosed 2006–2023 [31]. | 4 (M–H) | Wide projects and CWEs; one family | Several language families (H) |
| | RE | Data and collection scripts on GitHub; no build environment, PoC or trigger input [31]. | 1 (L) | Static data; scripts collect only | Compilable code or partial state rebuild (L–M) |
| ReVeal [15] | LV | Functions changed by Chromium and Debian security patches: vulnerable pre-patch, non-vulnerable post-patch; unchanged functions labeled clean; non-security changes not filtered [15]. | 1 (L) | No audit; unfiltered patches | ≥50% or partial filter (L–M) |
| | ES | Per label: developers’ security patch + its Chromium or Debian issue-tracker record [15]. | 3 (M) | Patch + issue record per sample | Expert review of all samples, or partial execution (M–H) |
| | CC | Isolated function as a code-property graph (AST, control flow, data flow); no file or cross-function context [15]. | 1 (L) | Isolated function; graph is intra-function | Partial cross-function context (L–M) |
| | PQ | Samples linked to Chromium Bugzilla | 3 (M) | Per-sample issue/patch | Detailed processing |

| Resource | Dim. | Evidence Observed | Score | Rule met | Missing for next level |
| --- | --- | --- | --- | --- | --- |
| | | issue IDs and Debian security-tracker patches; processed datasets, graph extraction and model scripts on GitHub [15]. | | links; mining summarized | description (M–H) |
| | DI | 30 random 80:10:10 splits; measured raw-code duplication <0.6% [15]. | 2 (L–M) | Duplication <0.6%; random splits | Near-duplicate filtering (M) |
| | VD | C/C++ vulnerabilities from two sources (Chromium, Debian); no CWE types recorded [15]. | 1 (L) | Two sources; no CWEs | More projects or issue types (L–M) |
| | RE | Dataset and experiment code (data download, slicing, model training) on GitHub; no build environment, PoC or trigger input [15]. | 1 (L) | Static data; code replicates experiments only | Compilable code or partial state rebuild (L–M) |
| ReposVul [32] | LV | LLM judgements + four static-analysis tools separate vulnerability fixes from unrelated changes; authors’ sample check: 80–90% accuracy across four languages [32]. | 4 (M–H) | Midpoint 85% of 80–90% in 85–<95% | ≥95% audited, or execution-confirmed (H) |
| | ES | Per label: CVE and CWE description, fixing commit with message; checked by LLM and static-analysis judgments; authors verified a sample [32]. | 3 (M) | CVE + patch + automated checks + sampled review | Expert review of all samples, or partial execution (M–H) |
| | CC | Repositories downloaded at the parent commit during construction; inter-procedural caller/callee trees + file-, function- and line-level context [32]. | 5 (H) | Complete repository per sample | – |
| | PQ | Per sample: CVE/CWE IDs, fixing-commit metadata, parent/child commit references. Crawling, untangling, dependency extraction and trace-based filtering documented; code public [32]. | 5 (H) | Per-sample links + released pipeline | – |
| | DI | No de-duplication or train/test split; splitting left to users [32]. | 1 (L) | No de-dup; no split | Exact de-dup or low measured duplication (L–M) |
| | VD | 1,491 repositories; 236 CWE types; four languages (C, C++, Java, Python) [32]. | 5 (H) | Wide projects, CWEs, three families | – |
| | RE | Commit references + released dependency-extraction scripts allow partial reconstruction of vulnerable and fixed states; no build environment, PoC or trigger input [32]. | 2 (L–M) | Partial state rebuild; no trigger | Build/trigger artifacts for some samples (M) |
| ARVO [6] | LV | Labels confirmed by execution: PoC must crash the vulnerable version, not the fixed one. Automated bisection identifies the fixing patch with 89.4% accuracy [6]. | 5 (H) | Execution-confirmed, both classes (89.4% = patch ID only) | – |
| | ES | PoC run against the compiled vulnerable version reproduces each vulnerability; fix verified when the crash no longer occurs [6]. | 5 (H) | PoC crash + fix confirmed, every sample | – |
| | CC | Complete project source + dependencies at the vulnerable commit [6]. | 5 (H) | Complete repository per sample | – |
| | PQ | Per case: OSS-Fuzz issue, vulnerable and fixing commits, dependency versions. Reproduction and patch-location pipeline open source; database rebuildable from it [6]. | 5 (H) | Per-sample links + re-runnable pipeline | – |
| | DI | Duplicate crashes sharing a fixing patch detected, but some kept and | 3 (M) | Duplicates identified and labeled | Leakage-aware split (M–H) |

| Resource | Dim. | Evidence Observed | Score | Rule met | Missing for next level |
|---|---|---|---|---|---|
| | | labeled (PoCs exercise different paths); no leakage-aware split [6]. | | | |
| | VD | 6,138 vulnerabilities; 311 open-source projects, mostly C/C++ [6]. | 3 (M) | Moderate projects; one family | Wide projects and CWEs (M–H) |
| | RE | Per case: Docker environment, build scripts, PoC, vulnerable and fixed versions; one-command reproduction. 81% of attempted OSS-Fuzz issues reproduced; only these kept [6]. | 5 (H) | Every case builds; trigger + fix verified | – |
| CodeXGLUE [41] | LV | Defect-detection task reuses Devign’s manually labeled functions from security-related commits; audits report low accuracy for these labels [7, 23]. | 1 (L) | 24% [23] < 50%; lower audit used | ≥50% or partial filter (L–M) |
| | ES | Labels inherited from Devign: security experts reviewed every function from security-related commits [41]. | 4 (M–H) | Expert review of every sample | Execution evidence for every sample (H) |
| | CC | Isolated C function; no file, callers or callees [41]. | 1 (L) | Isolated function only | Partial cross-function context (L–M) |
| | PQ | Per function: source project (QEMU or FFmpeg) + Devign commit ID; processing only summarized [41]. | 3 (M) | Per-sample commit links; steps summarized | Detailed processing description (M–H) |
| | DI | Devign functions shuffled; random 80:10:10 split; no de-duplication reported [41]. | 1 (L) | No de-dup; random split | Exact de-dup or low measured duplication (L–M) |
| | VD | 27,318 C functions; two projects (QEMU, FFmpeg); no CWE types recorded [41]. | 1 (L) | Two projects; no CWEs | More projects or issue types (L–M) |
| | RE | Data, task definitions and baseline code public; no build environment, PoC or trigger input [41]. | 1 (L) | Static data; code trains models only | Compilable code or partial state rebuild (L–M) |
| JavaVulBench [42] | LV | Vulnerable/patched method pairs from CVE-linked fixing commits; vulnerable lines = lines the fix changes; commits with only non-code changes removed [42]. | 2 (L–M) | Partial filter (non-code commits); no audit | 70–<85% or full non-security filter (M) |
| | ES | Per label: CVE advisory (NVD or GitHub Security Advisories), CWE, fixing commit with diff [42]. | 3 (M) | CVE + patch per sample | Expert review of all samples, or partial execution (M–H) |
| | CC | Method + enclosing class and source file; vulnerable lines annotated [42]. | 3 (M) | Complete source files | Cross-file or repository-retrieved context (M–H) |
| | PQ | Per sample: CVE, CWE, publication date, fixing commit; method, class and file IDs; vulnerable lines. Extraction and filtering described step by step; scripts released [42]. | 5 (H) | Per-sample links + released scripts | – |
| | DI | Project-disjoint, temporal, Jaccard-deduplicated and unseen-CWE splits; contamination audit reported per model [42]. | 4 (M–H) | Near-dup removal and leakage-aware splits, separately | Both combined in one split (H) |
| | VD | 1,740 CVEs; 700+ Java projects; 225 CWE types [42]. | 4 (M–H) | Wide projects and CWEs; one language | Several language families (H) |
| | RE | Data, code, model checkpoints and a Docker pipeline reproducing the experiments archived on Zenodo; no environment to build the vulnerable projects or trigger the vulnerabilities [42]. | 1 (L) | Experiments rerun; vulnerabilities not | Compilable code or partial state rebuild (L–M) |
| MONO/MONOLENS [14] | LV | Multi-agent LLM pipeline removes 31.0% of patches as non-security and 16.7% as undecidable; on an expert-checked sample: 100% precision, 94.9–96.2% recall [14]. | 4 (M–H) | Filter P = 100%, R ≥ 94.9% (≥85%) | ≥95% audited label accuracy (H) |

| Resource | Dim. | Evidence Observed | Score | Rule met | Missing for next level |
| --- | --- | --- | --- | --- | --- |
| | ES | Labels backed by fixing commits and pull-request discussions; experts judged 84% of a sample of generated root-cause chains valid [14]. | 3 (M) | Patch per sample + sampled review | Expert review of all samples, or partial execution (M–H) |
| | CC | MONOLENS retrieves callers, variable initializations and structure definitions per function via static-analysis queries; full repository not shipped. Authors: 89% of vulnerabilities need context from more than one function [14]. | 4 (M–H) | Repository-retrieved cross-function context | Complete repository per sample (H) |
| | PQ | Per sample: CVE and CWE linked to repository, fixing commit and pull-request discussions; MONO framework and Joern scripts on GitHub [14]. | 5 (H) | Per-sample links + released scripts | – |
| | DI | One entry per unique CVE limits duplicates; no clone-aware de-duplication or leakage-aware split [14]. | 2 (L–M) | One entry per CVE; no split | Near-duplicate filtering (M) |
| | VD | 5,210 Java and C/C++ vulnerability pairs; eight CWE categories [14]. | 3 (M) | Two families; 8 CWE categories | Wide projects and CWEs (M–H) |
| | RE | Framework, dataset with enriched JSON context and Joern queries on GitHub; no build environment, PoC or trigger input [14]. | 1 (L) | Static data; tools analyse only | Compilable code or partial state rebuild (L–M) |
| PrimeVul [23] | LV | Two automated labeling methods (PRIMEVUL-ONEFUNC, PRIMEVUL-NVDCHECK): 86% and 92% accuracy in the authors’ expert review of a sample [23]. | 4 (M–H) | 86–92% in 85–<95% | ≥95% audited, or execution-confirmed (H) |
| | ES | Per label: function before and after the fix, developers’ fixing commit, NVD advisory; authors reviewed a sample [23]. | 3 (M) | CVE + patch per sample + sampled review | Expert review of all samples, or partial execution (M–H) |
| | CC | Isolated function; no file, callers or callees [23]. | 1 (L) | Isolated function only | Partial cross-function context (L–M) |
| | PQ | Per sample: CVE and NVD description linked to repository, fixing commit, timestamp. Labeling, de-duplication and chronological splitting described; code released [23]. | 5 (H) | Per-sample links + released code | – |
| | DI | Normalized exact de-duplication (no identical code across splits); chronological split keeps each commit’s functions together [23]. | 4 (M–H) | Exact de-dup + chronological split | Near-duplicate removal (H) |
| | VD | 140 CWE types; 755 C/C++ projects [23]. | 4 (M–H) | Wide projects and CWEs; one family | Several language families (H) |
| | RE | Evaluation and fine-tuning scripts released; no build environment, PoC or trigger input [23]. | 1 (L) | Static data; scripts evaluate only | Compilable code or partial state rebuild (L–M) |
| SCRBench [43] | LV | Two authors (security experts) manually verified the line-level labels to remove non-security changes [43]. | 4 (M–H) | Expert check of every label; no accuracy figure | ≥95% audited, or execution-confirmed (H) |
| | ES | Per label: developer’s fixing commit, staged diff, CVE/CWE advisory; two authors manually verified 100% of the 144 benchmark samples over 7 days [43]. | 4 (M–H) | CVE + patch + expert review of all 144 | Execution evidence for every sample (H) |
| | CC | Full Git repository per case, with staged changes before the commit [43]. | 5 (H) | Complete repository per sample | – |
| | PQ | Per case: CVE and CWE linked to repository, vulnerability-introducing | 4 (M–H) | Per-sample links + detailed description | Released re-runnable scripts (H) |

| Resource | Dim. | Evidence Observed | Score | Rule met | Missing for next level |
| --- | --- | --- | --- | --- | --- |
| | | and fixing commits, reconstructed pre-commit state. Construction described; no scripts released [43]. | | | |
| | DI | No de-duplication; no leakage-aware split (project or time) [43]. | 1 (L) | No de-dup; no leakage-aware split | Exact de-dup or low measured duplication (L–M) |
| | VD | 92 GitHub projects (Python, JavaScript, TypeScript); 33 CWE types across five security domains [43]. | 3 (M) | Moderate projects and CWEs; two families | Wide projects and CWEs (M–H) |
| | RE | Scripted checkout, reset and staging rebuild each case’s repository state in a Git sandbox [43]. | 3 (M) | Scripted state rebuild per sample | Build and trigger for most samples (M–H) |
| SeCodePLT [44] | LV | Manually verified seed examples mutated with LLMs; a generated example kept only if dynamic tests show its vulnerable version triggers the flaw and its patched version does not [44]. | 5 (H) | Execution-confirmed, both classes | – |
| | ES | Dynamic tests on every vulnerable and patched sample: flaw triggered before the fix, not after [44]. | 5 (H) | Execution evidence, every sample | – |
| | CC | C/C++ and Java samples include called functions and global variables; no full file or repository [44]. | 3 (M) | Function + callees + globals | Cross-file or repository-retrieved context (M–H) |
| | PQ | Per task (JSON record): CVE and CWE IDs, pre-and post-fix code [44]. | 3 (M) | Per-sample CVE/CWE links; steps summarized | Detailed processing description (M–H) |
| | DI | Near-duplicates (similarity >0.8) removed; semantics-preserving mutation reduces memorization; no leakage-aware split [44]. | 3 (M) | Near-dup filter (>0.8); no split | Leakage-aware split (M–H) |
| | VD | 44 CWE types; three languages (Python, C/C++, Java) [44]. | 4 (M–H) | Moderate CWEs; three families | Wide CWE and project breadth (H) |
| | RE | Public dynamic evaluation harness runs every vulnerable and patched sample and checks whether the flaw is triggered [44]. | 5 (H) | Every sample runs; trigger + fix checked | – |
| SecRepoBench [10] | LV | Task kept only if pre-patch code crashes on the OSS-Fuzz PoC and patched code does not [10]. | 5 (H) | Execution-confirmed, both classes | – |
| | ES | Every task: OSS-Fuzz PoC crashes vulnerable code, not patched code; developer-written unit tests check functional correctness [10]. | 5 (H) | PoC crash + fix confirmed, every task | – |
| | CC | Full repository per task; agents can inspect the complete codebase and dependencies [10]. | 5 (H) | Complete repository per task | – |
| | PQ | Per task: GitHub repository, commit hash, target function with line range, CWE. Construction described; no scripts released [10]. | 4 (M–H) | Per-sample links + detailed description | Released re-runnable scripts (H) |
| | DI | De-duplicated by fixing-commit hash; semantics-preserving mutation reduces memorization; no leakage-aware split [10]. | 3 (M) | Exact de-dup + contamination control | Leakage-aware split (M–H) |
| | VD | 17 OSS-Fuzz crash types (mostly memory safety); 15 CWE types; 27 C/C++ repositories [10]. | 3 (M) | Moderate projects and CWEs; one family | Wide projects and CWEs (M–H) |
| | RE | Each task builds in an ARVO Docker container; unit tests check the code; OSS-Fuzz PoC checks whether the vulnerability is triggered [10]. | 5 (H) | Every task builds; trigger + fix verified | – |
| SecVulEval | LV | From CVE-linked fixing commits: | 3 (M) | Construction filters | 85–<95%, or expert |

| Resource | Dim. | Evidence Observed | Score | Rule met | Missing for next level |
| --- | --- | --- | --- | --- | --- |
| [45] | | pre-fix functions vulnerable, post-fix non-vulnerable, modified statements annotated. To reduce noise, only functions that are the sole change in their file, or named in the CVE or commit message, are kept [45]. | | tangled changes; no audit | check of every label (M–H) |
| | ES | Per label: NVD CVE record, CWE, fixing commit with message, modified statements [45]. | 3 (M) | CVE + patch per sample | Expert review of all samples, or partial execution (M–H) |
| | CC | Function + five kinds of external context: arguments, called functions, type definitions, globals, environment [45]. | 3 (M) | Function + cross-function context | Cross-file or repository-retrieved context (M–H) |
| | PQ | Per sample: CVE and CWE linked to repository, fixing commit (hash, message), changed files, functions and statements, pre-/post-fix code. Collection, filtering, de-duplication and context extraction described step by step; scripts released [45]. | 5 (H) | Per-sample links + released scripts | – |
| | DI | Normalized MD5 hashing removes all exact duplicates among 25,440 functions; no near-duplicate filtering or leakage-aware split [45]. | 2 (L–M) | Exact de-dup only; no split | Near-duplicate filtering (M) |
| | VD | 5,867 CVEs; 707 C/C++ projects; 145 CWE types [45]. | 4 (M–H) | Wide projects and CWEs; one family | Several language families (H) |
| | RE | Data and code on Hugging Face and GitHub; no build environment, PoC or trigger input [45]. | 1 (L) | Static data only | Compilable code or partial state rebuild (L–M) |
| VulBench [46] | LV | Every label verified by human experts, who examine the code and confirm whether a vulnerability is present [46]. | 4 (M–H) | Expert check of every label; no accuracy figure | ≥95% audited, or execution-confirmed (H) |
| | ES | Experts verify every label; CTF exploits and MAGMA runtime canaries also confirm by execution for fewer than half of the entries [46]. | 4 (M–H) | Expert review of all + partial execution | Execution evidence for every sample (H) |
| | CC | CTF: every function in the binary. MAGMA: related functions and macros as inter-procedural context [46]. | 3 (M) | Related functions/macros or whole small binary | Cross-file or repository-retrieved context (M–H) |
| | PQ | Per sample: source ID (CTF binary name, MAGMA bug ID, or CVE with commit link and repository) + CWE type. Filtering of noisy commits and false-positive static-analysis findings described; no processing scripts released [46]. | 4 (M–H) | Per-sample IDs + detailed description | Released re-runnable scripts (H) |
| | DI | No de-duplication; no leakage-aware split (project, time or CVE) [46]. | 1 (L) | No de-dup; no leakage-aware split | Exact de-dup or low measured duplication (L–M) |
| | VD | Real-world C/C++ programs + CTF challenges; 11 vulnerability categories [46]. | 3 (M) | 11 categories; one family | Wide projects and CWEs (M–H) |
| | RE | CTF binaries with working exploits and MAGMA builds with runtime canaries allow triggering, but only for these subsets (fewer than half of the entries) [46]. | 3 (M) | Trigger artifacts for < half of entries | Build and trigger for most samples (M–H) |
| VulGate [47] | LV | Merges ten existing datasets; rule-based filters remove noisy samples. A sample of entries manually reviewed; vulnerable and fixing lines annotated [47]. | 3 (M) | Rule-based non-security filter; no accuracy figure | 85–<95%, or expert check of every label (M–H) |
| | ES | Labels from Git commits linked to | 3 (M) | CVE + patch per | Expert review of all |

| Resource | Dim. | Evidence Observed | Score | Rule met | Missing for next level |
| --- | --- | --- | --- | --- | --- |
| | | CVE advisories with CVSS scores above 5 [47]. | | sample + sampled review | samples, or partial execution (M–H) |
| | CC | 236,663 function-level samples (vulnerable and secure) from GitHub projects; single function, no file, callers or callees [47]. | 1 (L) | Isolated function only | Partial cross-function context (L–M) |
| | PQ | Per sample: vulnerable and patched function, vulnerable and fixing lines, CWE, commit metadata. Merging, filtering and review documented; scripts on GitHub [47]. | 5 (H) | Per-sample links + released scripts | – |
| | DI | Clone filtering removes duplicates and near-duplicates; random 80:10:10 split across the ten merged sources [47]. | 3 (M) | Clone filtering; random split | Leakage-aware split (M–H) |
| | VD | 792 open-source C/C++ projects; 180 CWE categories [47]. | 4 (M–H) | Wide projects and CWEs; one family | Several language families (H) |
| | RE | Datasets and scripts publicly released on GitHub; no build environment, PoC or trigger inputs documented [47]. | 1 (L) | Static data; scripts process data only | Compilable code or partial state rebuild (L–M) |

*Notes:* Scores use L = 1, L–M = 2, M = 3, M–H = 4 and H = 5. *Rule met* names the criterion in Table 6 or Table S2 that the evidence satisfies; *Missing for next level* names the criterion for the next score up, with that level in brackets; “–” marks the top level. Undocumented properties are treated as absent, and where an audit conflicts with the original documentation, the audit is used. Scores match Table 7.

Table S2: Criteria of Intermediate Levels

| Category | Description |
| --- | --- |
| Considerations | Defined in this table →applied directly; otherwise L–M and M–H follow the Partial outcome (Algorithm 1).<br>Independent audits override authors’ claims; conflicting audits →lower figure.<br>For LV where positive-label accuracy is reported separately, it is used.<br>For resources without official splits, including evaluation-only benchmarks, DI is rated on de-duplication and contamination controls.<br>For VD (C and C++), and (JavaScript and TypeScript), each count as one language family; breadth is judged against the assessed corpus (e.g., Medium for Big-Vul, 348 projects and 91 CWE types; Wide for DiverseVul, 797 projects and 150 CWE types). “Every sample” = every sample in the released dataset. |
| LV L–M | Measured accuracy 50–<70%, or filtering that removes only part of the non-security changes. |
| LV M–H | Measured accuracy 85–<95%; expert verification of every label without an accuracy figure; or a non-security filter whose precision and recall, measured on an expert-checked sample, are both at least 85%, without an accuracy figure for the released labels. |
| ES L–M | Static-analysis or heuristic labels supported by commit history or sampled review, without a CVE or patch record for each sample; labels resting mainly on analyzer output are rated L–M even when a sample is reviewed. |
| ES M–H | Expert review of every sample, or dynamic confirmation for only part of the samples (e.g., Devign, VulBench). |
| CC L–M | Some cross-function context (e.g., callees only), without complete files. |
| CC M–H | Cross-function context extended across files or retrieved from the repository, without the complete repository for every sample. |
| PQ L–M | Some samples are linked to their source, but coverage is incomplete. |
| PQ M–H | Per-sample links as for Medium, with processing steps described in detail but no released code. Partial release of the processing code, without a detailed description of the remaining steps, does not raise the rating above Medium. |
| DI L–M | Exact de-duplication only, low measured duplication, or construction that limits duplicates (e.g., one entry per CVE); random or no split. |
| DI M–H | De-duplication and a leakage-aware split, but not combined in one split or without near-duplicate removal. |
| VD L–M | A few projects in one language, with a limited set of issue types not mapped to CWEs. |
| VD M–H | Wide breadth in projects and CWEs but one language family, or many CWEs and languages with limited real-world projects. |
| RE L–M | Code can be compiled or repository states partly reconstructed, but no vulnerability can be triggered. |
| RE M–H | Build and trigger artifacts for most samples, but not every sample. |